\documentclass[11pt,logo,onecolumn,copyright]{nvidiatechreport}

\usepackage{microtype}
\microtypesetup{tracking=false} %
\usepackage{graphicx,booktabs,multirow,array,xcolor,colortbl,xspace}
\usepackage{amsmath,amssymb}
\usepackage{tikz}
\usetikzlibrary{arrows.meta,positioning,fit,calc,backgrounds,shapes.geometric,patterns}
\usepackage{hyperref}
\usepackage{natbib}
\setcitestyle{authoryear,round,citesep={;},aysep={,},yysep={;}}
\renewcommand{\cite}[1]{\citep{#1}}

\newcommand{\sys}{\textsf{Atrium}\xspace}
\definecolor{nvgreen}{HTML}{76B900}
\newcommand{\figref}[1]{Figure~\ref{#1}}
\newcommand{\tabref}[1]{Table~\ref{#1}}
\newcommand{\secref}[1]{\S\ref{#1}}
\newcommand{\appref}[1]{Appendix~\ref{#1}}

\DeclareRobustCommand{\stepmark}[1]{\tikz[baseline=(s.base)]\node[circle, fill=black!88, text=white, inner sep=0pt,
  minimum size=1.15em, font=\sffamily\bfseries\scriptsize] (s) {#1};}
\definecolor{stepwarm}{HTML}{D94A35}
\DeclareRobustCommand{\stepmarkw}[1]{\tikz[baseline=(s.base)]\node[circle, fill=stepwarm, text=white, inner sep=0pt,
  minimum size=1.15em, font=\sffamily\bfseries\scriptsize] (s) {#1};}

\newcommand{\dpar}[1]{\par\smallskip\noindent\textbf{#1}~}

\newcommand{\yBest}{269{,}338\xspace}            %

\newcommand{\xBest}{152.3\xspace}                %
\newcommand{\ttftBestPfifty}{1.71\,s\xspace}     %
\newcommand{\ttftBestPninety}{3.71\,s\xspace}    %
\newcommand{\hitBest}{95.18\,\%\xspace}         %
\newcommand{\reqBest}{249{,}285\xspace}          %
\newcommand{\sessBest}{1{,}700\xspace}
\newcommand{\ySixteen}{254{,}871\xspace}         %
\newcommand{\xSixteen}{186.8\xspace}
\newcommand{\ttftSixteen}{4.22\,s\xspace}
\newcommand{\sessSixteen}{1{,}600\xspace}

\newcommand{\yAtrFifteen}{247{,}786\xspace}       %
\newcommand{\xAtrFifteen}{179.1\xspace}
\newcommand{\ttftAtrFifteen}{3.57\,s\xspace}
\newcommand{\yAtrFourteen}{239{,}892\xspace}      %
\newcommand{\xAtrFourteen}{181.1\xspace}
\newcommand{\ttftAtrFourteen}{2.77\,s\xspace}
\newcommand{\yAtrFourteenB}{239{,}970\xspace}     %
\newcommand{\xAtrFourteenB}{185.6\xspace}
\newcommand{\yAtrThirteen}{219{,}947\xspace}      %
\newcommand{\yAtrThirteenSpread}{0.42\,\%\xspace}
\newcommand{\xAtrThirteenLo}{186.3\xspace}
\newcommand{\xAtrThirteenHi}{191.5\xspace}

\newcommand{\stgBytes}{1\,GiB\xspace}             %
\newcommand{\stgGather}{0.68\,ms\xspace}          %
\newcommand{\stgScatter}{0.76\,ms\xspace}         %
\newcommand{\trtOverMc}{1.48$\times$\xspace}       %
\newcommand{\sglOverNat}{1.68$\times$\xspace}     %
\newcommand{\ySGL}{160{,}731\xspace}              %
\newcommand{\xSGL}{207.8\xspace}
\newcommand{\ttftSGL}{14.2\,s\xspace}
\newcommand{\sessSGL}{1{,}248\xspace}
\newcommand{\gpusSGL}{44\xspace}
\newcommand{\gpusSGLSecond}{40\xspace}             %
\newcommand{\ySGLSys}{149{,}119\xspace}           %
\newcommand{\xSGLSys}{218.9\xspace}
\newcommand{\ttftSGLSys}{9.3\,s\xspace}
\newcommand{\sessSGLSys}{896\xspace}

\newcommand{\museAtrY}{115{,}728\xspace}          %
\newcommand{\museAtrX}{87.5\xspace}               %
\newcommand{\museAtrSess}{756\xspace}             %
\newcommand{\museAtrGpus}{32\xspace}              %
\newcommand{\museAtrTTFT}{5.15\,s\xspace}         %
\newcommand{\museLruY}{109{,}926\xspace}          %
\newcommand{\museLruX}{94.7\xspace}               %
\newcommand{\museLruSess}{700\xspace}             %
\newcommand{\museMcY}{78{,}098\xspace}            %
\newcommand{\museMcX}{147.4\xspace}               %
\newcommand{\museMcSess}{790\xspace}              %
\newcommand{\musePubY}{85{,}846\xspace}           %
\newcommand{\musePubX}{85.8\xspace}               %
\newcommand{\musePubSess}{64\xspace}              %
\newcommand{\museAtrMidY}{77{,}972\xspace}        %
\newcommand{\museAtrMidX}{218.3\xspace}           %
\newcommand{\museMcMidY}{73{,}173\xspace}         %
\newcommand{\museMcMidX}{218.4\xspace}            %
\newcommand{\museAtrHiY}{43{,}234\xspace}         %
\newcommand{\museAtrHiX}{410.6\xspace}            %
\newcommand{\museMcHiY}{44{,}217\xspace}          %
\newcommand{\museMcHiX}{403.2\xspace}             %
\newcommand{\museJoin}{400\xspace}                %
\newcommand{\museShownPub}{11\xspace}             %
\newcommand{\museShownMc}{8\xspace}               %
\newcommand{\museShownAtr}{12\xspace}             %
\newcommand{\museShownAda}{five\xspace}           %
\newcommand{\museShownLru}{seven\xspace}          %
\newcommand{\musePubFetched}{2026-12-19\xspace}   %
\newcommand{\museMcPoints}{9\xspace}              %
\newcommand{\museAtrLeftMax}{1.0\,\%\xspace}      %

\newcommand{\museLruHit}{95.24\,\%\xspace}       %
\newcommand{\museTarget}{8\,s\xspace}             %
\newcommand{\museEqMid}{6.0--11.0\,\%\xspace}     %
\newcommand{\museEqMidLo}{155.4\xspace}           %
\newcommand{\museEqMidHi}{331.8\xspace}           %
\newcommand{\museMcPrio}{1.3\,\%\xspace}          %
\newcommand{\museAnchDiff}{0.5\,\%\xspace}        %
\newcommand{\museForkOffA}{4.3\,\%\xspace}        %
\newcommand{\museForkOffB}{4.2\,\%\xspace}        %
\newcommand{\museForkOffATTFT}{10.27\,s\xspace}   %
\newcommand{\museForkOffBTTFT}{8.11\,s\xspace}    %
\newcommand{\museForkOnATTFT}{7.94\,s\xspace}     %
\newcommand{\museForkOnBTTFT}{6.32\,s\xspace}     %
\newcommand{\museForkHitOn}{96.29 and 96.39\,\%\xspace}  %
\newcommand{\museForkHitOff}{95.95 and 96.01\,\%\xspace} %
\newcommand{\hcapGib}{10.7\,GiB\xspace}           %
\newcommand{\hcapAtrHit}{94.72--95.81\,\%\xspace} %
\newcommand{\hcapMcHit}{88.37--92.81\,\%\xspace}  %
\newcommand{\hcapNatHit}{90.25--91.91\,\%\xspace} %
\newcommand{\hcKneeFull}{727\xspace}              %
\newcommand{\hcKneeSeventyFive}{611\xspace}       %
\newcommand{\hcKneeFifty}{528\xspace}             %
\newcommand{\hcPredSeventyFive}{630\xspace}       %
\newcommand{\hcPredFifty}{535\xspace}             %
\newcommand{\hcHostOnlySeventyFive}{545\xspace}   %
\newcommand{\hcHostOnlyFifty}{364\xspace}         %
\newcommand{\hcPassSeventyFive}{590\xspace}       %
\newcommand{\hcPassFifty}{495\xspace}             %
\newcommand{\trkTotal}{7{,}684\,GiB\xspace}       %
\newcommand{\trkDecHBM}{1{,}948\,GiB\xspace}           %
\newcommand{\hoDRatio}{0.67--0.70\xspace}         %
\newcommand{\hoKneeLo}{500\xspace}                %
\newcommand{\hoKneeHi}{590\xspace}                %
\newcommand{\hoBestOwn}{22.4\,\%\xspace}          %
\newcommand{\orcHitThirteen}{96.47\,\%\xspace}    %
\newcommand{\orcShareThirteen}{99.3\,\%\xspace}   %
\newcommand{\orcHitThirteenB}{96.48\,\%\xspace}   %
\newcommand{\orcShareThirteenB}{99.4\,\%\xspace}  %
\newcommand{\orcHitBest}{95.78\,\%\xspace}        %
\newcommand{\orcShareBest}{99.4\,\%\xspace}       %
\newcommand{\hitCeilBest}{96.89\,\%\xspace}       %
\newcommand{\orcShareTrt}{99.1--100.0\,\%\xspace} %
\newcommand{\orcHitTrt}{96.00\,\%\xspace}         %
\newcommand{\orcCapTrt}{9{,}688\,GiB\xspace}      %
\newcommand{\orcShareAll}{99.1--100.0\,\%\xspace} %
\newcommand{\orcShare}{98.7--100.0\,\%\xspace}    %
\newcommand{\oosRuns}{47\xspace}                  %
\newcommand{\oosMax}{1.055\xspace}                %
\newcommand{\oosSatN}{10\xspace}                  %
\newcommand{\oosSatRange}{0.92--1.06\xspace}      %

\newcommand{\mcRunsN}{102\xspace}                  %
\newcommand{\mcCapLong}{600\,s\xspace}             %
\newcommand{\mcSatP}{4\,s\xspace}                  %
\newcommand{\mcNearP}{15\,s\xspace}                %
\newcommand{\mcFitN}{55\xspace}                    %
\newcommand{\mcTheta}{8.13\times10^{8}}            %
\newcommand{\mcThetaSe}{0.8\,\%\xspace}            %
\newcommand{\mcResid}{6.0\,\%\xspace}              %
\newcommand{\mcRtwo}{0.86\xspace}                  %
\newcommand{\mcGoodN}{20\xspace}                   %
\newcommand{\mcPred}{$-$7.5 to +12.9\,\%\xspace}       %
\newcommand{\mcBand}{5\,\%\xspace}                 %
\newcommand{\mcSGLbound}{329.3k\xspace}            %
\newcommand{\mcSGLratio}{0.82\xspace}              %
\newcommand{\mcSysKV}{9.25\,TiB\xspace}           %
\newcommand{\mcAtRest}{5.66\,TiB\xspace}           %
\newcommand{\mcRunning}{1.34\,TiB\xspace}          %
\newcommand{\mcDatr}{7.00\,TiB\xspace}             %
\newcommand{\mcDshm}{4.77\,TiB\xspace}             %
\newcommand{\mcDshmWait}{4.33\,TiB\xspace}         %
\newcommand{\mcDnatWait}{3.03--3.29\,TiB\xspace}   %
\newcommand{\mcPools}{16\xspace}                   %
\newcommand{\mcWorkingSet}{3.9--4.5\,TiB\xspace}   %
\newcommand{\mcWperSess}{5.3--6.1\,GiB\xspace}     %
\newcommand{\mcStoreSide}{0.3--0.8\,TiB\xspace}    %
\newcommand{\mcUoverL}{0.05\xspace}                %
\newcommand{\mcSecondOrder}{2.5\,\%\xspace}        %
\newcommand{\mcGiveUp}{30\,s\xspace}               %
\newcommand{\mcWholeTurns}{19\xspace}              %
\newcommand{\mcUKnee}{7k\xspace}                   %

\newcommand{\ctlHostAuto}{5.17\,TiB\xspace}        %
\newcommand{\deadAgeThree}{316\,s\xspace}          %
\newcommand{\deadAgeSix}{630\,s\xspace}            %
\newcommand{\deadAgeTwelve}{1{,}258\,s\xspace}     %
\newcommand{\ilThreeOosA}{98.7k\xspace}           %
\newcommand{\oosAtr}{96.6k\xspace}                %
\newcommand{\gTwelveIL}{83.9k\xspace}             %
\newcommand{\gTwelveTuned}{86.5k\xspace}          %
\newcommand{\isCPU}{6.5\,ms\xspace}               %
\newcommand{\isCore}{17.5\,\%\xspace}             %
\newcommand{\dirSatReq}{120\xspace}               %
\newcommand{\dirSatSys}{4.4\xspace}             %
\newcommand{\ilThreeAutoMean}{113.3k\xspace}      %
\newcommand{\gpAtr}{113.9k\xspace}                %
\newcommand{\gpShmAutoMean}{87.5k\xspace}         %
\newcommand{\gpNat}{64.5k\xspace}                 %
\newcommand{\ctlOverShm}{1.30$\times$\xspace}         %
\newcommand{\ctlOverNat}{1.76$\times$\xspace}         %
\newcommand{\ctlSessAtr}{756\xspace}              %
\newcommand{\ctlSessBaseLo}{450\xspace}           %
\newcommand{\ctlSessBaseHi}{600\xspace}           %
\newcommand{\ctlHostSix}{4.7\,TiB\xspace}         %
\newcommand{\natHost}{162\,GiB\xspace}            %
\newcommand{\natHostTotal}{2.5\,TiB\xspace}       %
\newcommand{\gpShmAuto}{90.1k\xspace}             %
\newcommand{\gpAtrFive}{100.7k\xspace}            %
\newcommand{\gpNatFive}{54.2k\xspace}             %
\newcommand{\ilThreeSixSevenFive}{110.3k\xspace}  %
\newcommand{\gpLFourAuto}{107.5k\xspace}          %
\newcommand{\gpShmVAuto}{97.7k\xspace}            %
\newcommand{\gpAtrFortyTwo}{116.5k\xspace}        %
\newcommand{\ldwShm}{54.5k\xspace}                %
\newcommand{\ldwLThree}{94.9k\xspace}             %
\newcommand{\ldwVZero}{108.5k\xspace}             %
\newcommand{\ldwLFiveRange}{107.8--111.5k\xspace}    %
\newcommand{\ldwIlThreeRange}{104.8--112.5k\xspace}  %

\newcommand{\shmAffSix}{81.7k\xspace}             %
\newcommand{\shmLbSix}{83.0k\xspace}              %
\newcommand{\dirCpuReplayOne}{6.3\,ms\xspace}     %
\newcommand{\dirCpuReplayEight}{9.9\,ms\xspace}   %
\newcommand{\dirCoreCallMax}{1.7\,ms\xspace}      %

\newcommand{\capTotal}{15.4\,TB\xspace}
\newcommand{\capPHBM}{1.9\,TB\xspace}
\newcommand{\capDHBM}{2.87\,TB\xspace}
\newcommand{\capDHost}{4.5\,TB\xspace}
\newcommand{\capPHost}{6.09\,TB\xspace}

\newcommand{\dupShareSGL}{8.2\,\%\xspace}          %
\newcommand{\dupShareShm}{8.0--8.6\,\%\xspace}      %
\newcommand{\dupBeforeMean}{1.2\,TB\xspace}        %

\newcommand{\dupAfter}{0.1\,TB\xspace}              %

\newcommand{\nInputPerTurn}{150{,}801\xspace}      %
\newcommand{\nNewPerTurn}{6{,}469\xspace}         %
\newcommand{\hitCeil}{96.96\,\%\xspace}             %
\newcommand{\hitHour}{95.82\,\%\xspace}             %

\newcommand{\sessThirteen}{1{,}300\xspace}
\newcommand{\maxRunning}{24\xspace}
\newcommand{\pageBytes}{1{,}965{,}568 bytes\xspace}

\newcommand{\readBackGB}{4.4\,GB\xspace}            %

\newcommand{\idleCap}{300\,s\xspace}

\newcommand{\pFreeGiB}{51--80\,GiB\xspace}
\newcommand{\phInflightMean}{16.7\,\%\xspace}     %
\newcommand{\phInflightPeak}{90\,\%\xspace}       %
\newcommand{\phStatic}{55\,\%\xspace}             %
\newcommand{\phFreeMean}{83.3\,\%\xspace}         %
\newcommand{\phFreeGain}{52\,\%\xspace}           %
\newcommand{\phHeld}{71.7\,\%\xspace}             %
\newcommand{\phHeldGain}{30\,\%\xspace}           %
\newcommand{\pPoolFree}{about 94\,\%\xspace}
\newcommand{\genShare}{25.1\,\%\xspace}

\newcommand{\noiseHour}{0.22\,\%\xspace}
\newcommand{\ttftAtrThirteen}{4.55--4.72\,s\xspace}

\newcommand{\runningOnHost}{0.006\,TB\xspace}      %

\newcommand{\hitHourB}{95.86\,\%\xspace}
\newcommand{\hitCeilB}{96.95\,\%\xspace}

\newcommand{\hitNoRest}{94.0\,\%\xspace}
\newcommand{\hitRest}{95.9\,\%\xspace}

\newcommand{\hookShare}{0.25\,\%\xspace}

\newcommand{\hookCallPrefill}{7.14\,\textmu s\xspace}
\newcommand{\hookCallDecode}{7.62\,\textmu s\xspace}
\newcommand{\planRTTpfifty}{0.99\,ms\xspace}
\newcommand{\planRTTpnn}{85\,ms\xspace}
\newcommand{\readWait}{1.1\,ms\xspace}            %
\newcommand{\readWaitShare}{0.9\,\%\xspace}       %
\newcommand{\hwNIC}{93--97\,GB/s\xspace}           %
\newcommand{\rdBatches}{103{,}228\xspace}          %
\newcommand{\rdDemandPfifty}{9.2--10.0\,GB/s\xspace} %
\newcommand{\rdDemandPninety}{33--39\,GB/s\xspace}
\newcommand{\rdDemandPnn}{55--72\,GB/s\xspace}
\newcommand{\rdRatioPnn}{0.68--0.89\xspace}        %
\newcommand{\rdWaitFirst}{1.1\,ms\xspace}          %
\newcommand{\rdWaitRest}{0.4--0.8\,ms\xspace}      %
\newcommand{\rdWaitShare}{0.3--0.9\,\%\xspace}     %
\newcommand{\rdWaitAhead}{0.27\,ms\xspace}         %
\newcommand{\zoReadWait}{0.3--0.9\,ms\xspace}      %
\newcommand{\injGPUmed}{$-$0.3\,\%\xspace}
\newcommand{\injGPUpninety}{$-$2.0\,\%\xspace}
\newcommand{\injHostRead}{$-$0.07\,\%\xspace}           %
\newcommand{\injHostReadSpread}{0.05--0.08 points\xspace}
\newcommand{\injHostWrite}{+0.02 to +0.04\,\%\xspace}
\newcommand{\injHostWriteSpread}{0.37--0.43 points\xspace}
\newcommand{\pacingUnsliced}{+2{,}400 to +2{,}800\,\%\xspace}
\newcommand{\pacingUnslicedAbs}{2{,}400--2{,}800\,\%\xspace} %
\newcommand{\pacingTen}{+0.92\,\%\xspace}
\newcommand{\pacingFive}{+0.32\,\%\xspace}        %
\newcommand{\pacingNoiseFloor}{0.49\,\%\xspace}   %
\newcommand{\pacingStep}{7.3\,ms\xspace}           %
\newcommand{\demoteCapEval}{30\,GB/s\xspace}
\newcommand{\movesHour}{234{,}375\xspace}

\newcommand{\parkIngest}{75\,GB/s\xspace}
\newcommand{\parkReclaim}{2.5\,ms\xspace}
\newcommand{\parkForward}{within $\pm$0.2\,\%\xspace}
\newcommand{\parkSpare}{0.90\,TB\xspace}

\newcommand{\parkHit}{0.98 points\xspace}
\newcommand{\parkTokens}{$-$19\,\%\xspace}

\newcommand{\sessFifteen}{1{,}500\xspace}
\newcommand{\simHitSteady}{94.90\,\%\xspace}      %

\newcommand{\simHit}{94.83\,\%\xspace}
\newcommand{\simHitHW}{94.97\,\%\xspace}

\newcommand{\simNewBase}{7{,}582\xspace}
\newcommand{\simHostSmall}{0.66 points\xspace}
\newcommand{\simNewHostSmall}{6{,}600\xspace}
\newcommand{\simHostLarge}{1.00 points\xspace}
\newcommand{\simNewHostLarge}{6{,}098\xspace}
\newcommand{\simNewPHBM}{6{,}134\xspace}

\newcommand{\locShared}{10{,}900\xspace}
\newcommand{\locSGL}{6{,}713\xspace}
\newcommand{\locTRT}{9{,}729\xspace}
\newcommand{\pagesFromGPU}{686{,}512\xspace}
\newcommand{\pagesFromHost}{3{,}017{,}288\xspace}

\newcommand{\fuzzSeeds}{400\xspace}

\newcommand{\sessFifteenFifty}{1{,}550\xspace}
\newcommand{\yAtrFifteenFifty}{252{,}673\xspace}
\newcommand{\xAtrFifteenFifty}{177.0\xspace}
\newcommand{\ttftAtrFifteenFifty}{3.90\,s\xspace}
\newcommand{\ttftAtrFourteenB}{2.69\,s\xspace}
\newcommand{\noiseSegment}{0.60\,\%\xspace}             %

\newcommand{\pForwardHour}{84.6\,\%\xspace}          %
\newcommand{\pNewRate}{114.4k\xspace}             %

\newcommand{\sixMain}{13.1\,TB\xspace}            %
\newcommand{\sixPHBM}{1.60\,TB\xspace}            %
\newcommand{\sixDHostCap}{5.00\,TB\xspace}        %
\newcommand{\sixPHostCap}{6.18\,TB\xspace}        %
\newcommand{\capSnapDelay}{10 minutes\xspace}

\newcommand{\reuseSessions}{1{,}400\xspace}
\newcommand{\reuseNextTurn}{98.2\,\%\xspace}          %
\newcommand{\ceilNoPrefill}{under 0.01 points\xspace}  %

\newcommand{\zoStepMax}{0.09\,ms\xspace}            %
\newcommand{\zoNativeNoise}{0.17\,ms\xspace}        %
\newcommand{\zoPairSpread}{0.4\,ms\xspace}          %
\newcommand{\zoTimingDelta}{0.15--0.18\,ms\xspace}  %
\newcommand{\zoDemoteRateGPU}{0.04\,GB/s\xspace}    %
\newcommand{\zoTtftAll}{14\,ms\xspace}              %
\newcommand{\zoTtftDrift}{8\,ms\xspace}             %
\newcommand{\zoTtftVsRecompute}{0.45--3.40\,s\xspace} %
\newcommand{\zoHiRateGPU}{0.38--0.39\,GB/s\xspace}   %
\newcommand{\zoAgxRateGPU}{0.45--0.47\,GB/s\xspace}  %
\newcommand{\zoRateAdd}{0.13--0.22\,ms\xspace}       %
\newcommand{\zoPairAdd}{$-$0.01 to $+$0.45\,ms\xspace} %

\newcommand{\zoLoadSessions}{64\xspace}              %
\newcommand{\gsmMainPct}{94.8\,\%\xspace}
\newcommand{\gsmFixPct}{95.4\,\%\xspace}
\newcommand{\ckLoadPages}{839,021\xspace}

\newcommand{\yPub}{149{,}865\xspace}              %
\newcommand{\xPub}{203.3\xspace}
\newcommand{\sessPub}{920\xspace}
\newcommand{\pubRunDate}{2026-10-30\xspace}

\newcommand{\pubGpusLo}{16\xspace}
\newcommand{\pubGpusHi}{36\xspace}
\newcommand{\glmBeforeN}{13\xspace}               %
\newcommand{\sglFirstDate}{2026-12-02\xspace}
\newcommand{\sglLastDate}{2026-12-08\xspace}
\newcommand{\sglGpusLo}{20\xspace}
\newcommand{\sglGpusHi}{44\xspace}
\newcommand{\xSGLDecodeDP}{302.8\xspace}           %
\newcommand{\xBestNoAtr}{218.9\xspace}

\newcommand{\xJoin}{257.3\xspace}                    %

\newcommand{\deadAgeFromThree}{24\xspace}          %
\newcommand{\deadAgeFromSix}{27\xspace}            %
\newcommand{\deadAgeFromTwelve}{35\xspace}         %
\newcommand{\deadAgeDoneThree}{29\xspace}          %
\newcommand{\deadAgeDoneSix}{32\xspace}            %
\newcommand{\deadAgeDoneTwelve}{38\xspace}         %
\newcommand{\fctStructAuto}{1.19\xspace}           %
\newcommand{\fctEvictAuto}{1.08\xspace}            %
\newcommand{\fctStructSix}{1.21--1.24\xspace}      %
\newcommand{\fctEvictSix}{1.09--1.12\xspace}       %
\newcommand{\mcStoreBound}{4.48\,TiB\xspace}           %

\newcommand{\mcShmRunning}{0.43\,TiB\xspace}           %
\newcommand{\mcShmFaSix}{3.81--3.92\,TiB\xspace}       %
\newcommand{\mcShmBarShort}{0.05\,TiB\xspace}          %
\newcommand{\mcAtrAbove}{4--13\,\%\xspace}             %
\newcommand{\mcGenUnder}{1\,\%\xspace}               %
\newcommand{\mcGoodAllN}{23\xspace}                    %
\newcommand{\mcGoodInN}{21\xspace}                     %
\newcommand{\mcCPGoodIn}{176--206k\xspace}             %
\newcommand{\mcCPGoodLow}{146--150k\xspace}            %
\newcommand{\mcGoodLowUnder}{20--21\,\%\xspace}        %
\newcommand{\mcAtrGoodFa}{4.89--4.91\,TiB\xspace}      %
\newcommand{\mcGoodFaRatio}{1.41--1.42\xspace}         %
\newcommand{\mcShmGoodPer}{6.7--6.8\,GiB\xspace}       %
\newcommand{\mcAtrGoodPer}{6.6--6.7\,GiB\xspace}       %
\newcommand{\mcGoodSessRatio}{1.44\xspace}             %
\newcommand{\mcMhostAtr}{4.68\,TiB\xspace}             %
\newcommand{\mcMdecAtr}{2.65\,TiB\xspace}              %
\newcommand{\mcMpreAtr}{0.94\,TiB\xspace}              %
\newcommand{\mcBoundAtr}{6.93\,TiB\xspace}             %
\newcommand{\mcLittleN}{seven\xspace}                 %
\newcommand{\mcLittleFit}{5\,\%\xspace}               %
\newcommand{\dwBeforeAtr}{120.6k\xspace}       %
\newcommand{\dwBeforeVZero}{119.7k\xspace}     %
\newcommand{\dwBeforeHit}{94.2\,\%\xspace}     %
\newcommand{\dwAfterAtr}{116.9k\xspace}        %
\newcommand{\dwAfterVZero}{110.1k\xspace}      %
\newcommand{\dwAfterDiff}{6.1\,\%\xspace}      %
\newcommand{\ctlOverNatCI}{1.69--1.83\xspace}      %
\newcommand{\ctlOverShmCI}{1.24--1.35\xspace}      %
\newcommand{\ctlOverShmSix}{1.34$\times$\xspace}   %
\newcommand{\ctlOverShmSixCI}{1.30--1.39\xspace}   %
\newcommand{\shOverNat}{1.72$\times$\xspace}  %
\newcommand{\shOverShm}{1.33$\times$\xspace}  %
\newcommand{\ctlLineRuns}{46\xspace}              %
\newcommand{\ctlLineDev}{4.5\,\%\xspace}          %
\newcommand{\ctlLineRtwo}{0.99\xspace}            %
\newcommand{\abNoP}{8, 21 and 11\,\%\xspace}      %
\newcommand{\etNoPAtRest}{5.35--5.60\,TiB\xspace} %
\newcommand{\etWithPAtRest}{5.60--5.67\,TiB\xspace} %

\newcommand{\ladTunedRepeat}{1.2\,\%\xspace}%
\newcommand{\pubCheckDate}{2026-12-19\xspace}%

\newcommand{\papertitle}{Atrium: Toward Oracle-Level KV Cache Management}
\title{\papertitle}
\usepackage[most]{tcolorbox}
\definecolor{atrBoxBg}{HTML}{F6F9F3}
\definecolor{atrBoxRule}{HTML}{DFE8D8}
\definecolor{atrNote}{HTML}{596158}
\definecolor{atrDivider}{HTML}{D8E2D3}

\newcommand{\atrSerif}{\normalfont}
\newcommand{\atrAu}[1]{\mbox{#1}}
\newcommand{\atrStar}{\textsuperscript{\kern0.05em*}}
\newcommand{\atrHeading}[1]{{\normalfont\bfseries\fontsize{10}{12.5}\selectfont\color{OliveGreen}#1}}
\newcommand{\atrNoteText}[1]{{\normalfont\fontsize{9}{11}\selectfont\color{atrNote}#1}}

\newcommand{\atrAuthorBox}{%
\begin{tcolorbox}[enhanced, width=\linewidth, colback=atrBoxBg, colframe=atrBoxRule, boxrule=0.45pt, arc=4.5pt,
  left=12pt, right=12pt, top=9pt, bottom=7pt, boxsep=0pt, before skip=0pt, after skip=0pt]
  \raggedright
  \atrHeading{Core Contributors}\hspace{1.1em}\atrNoteText{* Project co-leads, co-first authors, equal contribution,
  randomized order}\par\vspace{4.5pt}
  {\atrSerif\fontsize{10}{13.6}\selectfont%
  \atrAu{Yangmin Li\atrStar}, \atrAu{Mingyuan Ma\atrStar}, \atrAu{Zheyu Fu}, \atrAu{Yueying Li},
  \atrAu{Pantea Zardoshti}\par}
  \vspace{4pt}{\color{atrDivider}\rule{\linewidth}{0.4pt}}\par\vspace{6pt}
  \atrHeading{Contributors}\par\vspace{3.5pt}
  {\atrSerif\fontsize{10}{13.6}\selectfont%
  \atrAu{Balaram Buddharaju}, \atrAu{Patrice Castonguay}, \atrAu{Kaixi Matteo Chen}, \atrAu{Pietro Cicotti},
  \atrAu{Kaunil Dhruv}, \atrAu{Akhil Goel}, \atrAu{Jacob Hinkle}, \atrAu{Grace Ho}, \atrAu{Peiheng Hu},
  \atrAu{Po-Han Huang}, \atrAu{Chien-Chun Hung}, \atrAu{Wonchan Lee}, \atrAu{Kyle Liang}, \atrAu{Julien Lin}, \atrAu{Simeng Liu},
  \atrAu{Liqiang Lu}, \atrAu{Ashwin Nanjappa}, \atrAu{Zachary Patel}, \atrAu{Rohith Reddy Rachala},
  \atrAu{Rajasi Saha}, \atrAu{Alex Settle}, \atrAu{Fan Shi}, \atrAu{Iman Tabrizian}, \atrAu{Jun Wan},
  \atrAu{Shu Wang}, \atrAu{Xiao Wang}, \atrAu{Yiqi Xue}, \atrAu{Shu-Hao Yeh}, \atrAu{Dongfeng Yu},
  \atrAu{Chulian Zhang}, \atrAu{Guiju Zhang}, \atrAu{Octi Zhang}, \atrAu{Yanxin Zhang}\par}
  \vspace{2pt}{\hfill\normalfont\fontsize{9}{11}\selectfont\color{atrNote}NVIDIA}\par
\end{tcolorbox}}

\makeatletter
\renewcommand{\maketitle}{\bgroup\setlength{\parindent}{0pt}\setlength{\parskip}{0pt}%
  {\raggedright\color{OliveGreen}\normalfont\bfseries\fontsize{17.3}{22}\selectfont\@title\par}%
  \vspace{13pt}%
  \atrAuthorBox\par
  \vspace{16pt}%
  \egroup
  {\abscontent}%
  \thispagestyle{firststyle}}
\makeatother

\hypersetup{pdftitle={\papertitle}, pdfauthor={Yangmin Li, Mingyuan Ma, Zheyu Fu, Yueying Li, Pantea Zardoshti, Balaram Buddharaju, Patrice Castonguay, Kaixi Matteo Chen, Pietro Cicotti, Kaunil Dhruv, Akhil Goel, Jacob Hinkle, Grace Ho, Peiheng Hu, Po-Han Huang, Chien-Chun Hung, Wonchan Lee, Kyle Liang, Julien Lin, Simeng Liu, Liqiang Lu, Ashwin Nanjappa, Zachary Patel, Rohith Reddy Rachala, Rajasi Saha, Alex Settle, Fan Shi, Iman Tabrizian, Jun Wan, Shu Wang, Xiao Wang, Yiqi Xue, Shu-Hao Yeh, Dongfeng Yu, Chulian Zhang, Guiju Zhang, Octi Zhang, Yanxin Zhang}}
\begin{abstract}
Agentic sessions resend their whole history every turn, so nearly all of a turn's input tokens were already processed
in an earlier turn. In disaggregated LLM serving, prefill recomputes every input token whose key--value (KV) state is
no longer cached. Throughput is therefore bounded by the cache hit rate, and the hit rate by how many distinct KV
blocks the system keeps where prefill can read them. Existing caches do not manage the GPU and host memory of a system
as one cache. An engine's cache is private to one server, a shared store behind the engines holds a running turn's KV
two or three times, and decode GPUs discard the KV they have just received or keep it for their own instance. We
observe that disaggregated serving already performs the data movement that an exclusive cache hierarchy needs,
because it hands every prompt's KV from prefill to decode. \sys makes the copy that decode receives the single main
copy of each block, so storing a turn moves no bytes and a running request's KV is counted once. One directory
places, demotes and evicts these copies across the HBM and host memory of both phases, and any prefill GPU reads them
with one-sided transfers. We take as the goal the oracle bound, the hit rate of one cache with the system's KV
capacity, reached with zero overhead, together with the throughput that prefill allows at that hit rate. On two
engines and two NVL72 systems, the measured hit rate reached \orcShareAll of the oracle hit rate, and with decode
saturated, \sys changed the decode step time by less than 1\,\%. On GB300 NVL72, the maximum throughput of
TensorRT-LLM with \sys was \trtOverMc that of TensorRT-LLM without \sys. On Vera Rubin NVL72, the maximum
throughput of SGLang with \sys was \sglOverNat that of SGLang without \sys.

\end{abstract}

\begin{document}
\maketitle
\suppressfloats[t] %
\section{Introduction}
\label{sec:intro}

\begin{figure}[t]
\centering
\includegraphics[width=\linewidth]{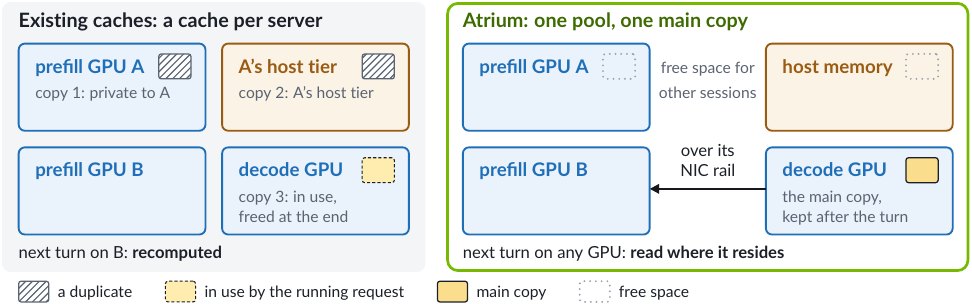}
\caption{A cache per server stores one session's KV up to three times, whereas \sys keeps one main copy that any server reads.
The panels show where one session's prefix KV resides after a turn. Left: with a cache per server, the KV is stored two or
three times, only the server that computed the KV can reuse it, and the decode GPU frees its copy when the request ends.
Right: in \sys, the copy the decode GPU received is the main copy and stays after the turn. The next turn reads
it with a one-sided read from whichever GPU receives that turn.}
\label{fig:problem}
\end{figure}

Agentic applications drive LLM serving with long multi-turn sessions, and each turn resends the session's whole
history with a tool's output or a user message appended~\cite{agentx}. In the 1,400-session run of
\secref{sec:eval-setup}, a turn carried \nInputPerTurn input tokens on average, and prefill computed only \nNewPerTurn
of them, because the cache held the rest. Disaggregated serving runs prefill and decode on separate
GPUs~\cite{distserve,splitwise,mooncake}. On long contexts, prefill computes every token that the cache misses and is
usually the bottleneck stage. Prefill work per turn is proportional to the miss rate, so raising the hit rate from
95 to 96\,\% removes a fifth of that work. Throughput therefore depends on whether a session's history is still
cached, in memory that prefill can read, when the session's next turn arrives seconds to minutes later. The hit rate
is bounded by the number of \emph{distinct} blocks that the system can hold where prefill can read them, because a
second copy of a block takes memory that could hold another block.

We take the \emph{oracle bound}~(\secref{sec:bound}) as the goal of a KV cache for disaggregated agentic serving. The oracle bound is the roofline hit rate of the system's
KV capacity run as one cache, reached with zero overhead, and the throughput that prefill allows at that hit rate. The
roofline hit rate is the highest hit rate that one cache with the system's KV capacity, holding each block once,
reaches under a given eviction policy, and we call it, reached with zero overhead, the \emph{oracle hit rate}. Zero
overhead means that no engine thread waits for the cache and no forward pass becomes longer.

A serving system has enough GPU and host memory to keep most of the sessions' histories, but existing caches do not
manage that memory as one cache~(\secref{sec:bg-loss}, \figref{fig:problem}). An engine's cache is private to one
server, so a turn hits only if the router sends it back to the server that computed its history~\cite{sglang,vllm}. A
store behind the engines shares KV across servers~\cite{mooncake,lmcache} at the cost of holding a running turn's KV
two or three times, in prefill's cache, in the store and on the decode GPU. The decode GPU frees the KV it has just
received when the request ends, or keeps it for its own instance only~\cite{memserve,hicache-pd}. Existing designs
therefore share a cache across servers only by adding a store copy. In our deployments, the duplicate KV from a store
copy of every running request took \dupShareShm of the memory that can hold KV~(\secref{sec:eval-capacity},
\appref{app:model}).

Storage caches faced the same duplication, and an \emph{exclusive} cache hierarchy keeps each block at one level only, so
the capacities of the levels add, at the price of moving blocks between levels~\cite{demote}. We observe that
disaggregated serving already moves every prompt's KV once, in the hand-off from prefill to decode. If the copy that
decode receives becomes the block's single main copy, the cache becomes an exclusive hierarchy whose fill costs no
extra data movement. A running request's KV is then counted once, and decode HBM becomes part of the pool while it
holds the KV that the session's next turn is most likely to reuse.

Dropping prefill's copy removes no block from the pool, because once the hand-off lands, decode holds every block that
prefill computed. Other requests read these blocks in place, even while the request that produced them is still
decoding. Dropping
prefill's copy also loses almost no hits. On the traces we serve, \reuseNextTurn of the reusable prefix tokens were
read by the same session's next turn, which the client sends only after the previous turn has ended. A prefill-side
copy would add only the reads that start during the hand-off itself, \ceilNoPrefill of the infinite-cache hit
rate~(\secref{sec:bg-workload}).

\sys~(\secref{sec:overview}) builds on the observation about the hand-off with two ideas. First, \emph{the hand-off is the
store}. The copy of each block that decode received stays in decode HBM after the turn as the block's main copy, so
storing a turn moves no bytes. Second, \emph{one directory} manages the memory of the whole system. The directory
records every block in the HBM of every prefill and decode GPU and in the host memory of every node, and decides
placement, demotion and eviction for all of them. Under memory pressure, the directory demotes KV over the path with
the lowest path cost, first from decode HBM to the host memory of the same node. The directory moves the KV that a
host would evict into the spare HBM of prefill GPUs. When no memory has free space, the directory evicts the unit that
ranks lowest in the whole system.

Building such a cache raises three problems. The engines own the memory that the cache uses. Each existing cache
evicts by its own order, and one cache for the whole system needs one order. Copies out of the decode GPUs that hold
the main copies compete with decoding.

\emph{(1)~One main copy while the engines own the memory.} Prefill produces KV and decode consumes it on different
nodes, and each engine allocates and frees its own pages on its own schedule. A cache that allocated or locked pages
on this path would add work to every engine step. \sys borrows the engine's pages instead of allocating its own, makes
decode's claim at the hand-off the only change of ownership, and lets a rank drop offered pages at once when its
engine needs those pages~(\secref{sec:design-copy}, \secref{sec:design-handoff}, \secref{sec:design-nowait}). In the
directory census, under \dupAfter of KV was held twice~(\secref{sec:eval-capacity}). Keeping the hand-off copy as the
main copy was the largest step of the ablation that starts from a shared store~(\secref{sec:eval-ctl}).

\emph{(2)~One eviction order for the whole system.} In existing deployments each cache evicts on its own. An engine
evicts from its GPU and host tiers by its own policy, and a store behind the engines evicts only the blocks that it
holds and cannot manage the engines' eviction. A block is therefore evicted because it ranks lowest in one cache,
while blocks that rank lower stay in other caches. The directory ranks every block in every location in one order
under one policy, demotes before it evicts, and evicts the unit that ranks lowest in the whole
system~(\secref{sec:design-demote}, \secref{sec:design-evict}). In our deployments, the measured hit rate reached
\orcShareAll of the oracle hit rate~(\secref{sec:eval-bound}). The policy is a parameter of the directory. \sys
supports recency eviction and a value-based order that ranks units by value per byte, including an adaptive variant
that estimates at run time the idle time after which a session is unlikely to return. When the client's idle cap
changed, the adaptive variant served close to the throughput of idle-age constants fitted to the benchmark's idle
cap~(\secref{sec:eval-ctl}).

\emph{(3)~Moving bytes without slowing decode.} Copies out of a decode GPU share its copy engines and NVLink with the
engine, and one bulk copy stalls every rank of an attention-data-parallel instance at its next collective. \sys moves
KV only under memory pressure, in paced slices and over paths that avoid decode's NVLink. Prefill reads one-sided,
layer by layer ahead of compute, under a lease granted only at the read~(\secref{sec:design-demote},
\secref{sec:design-read}). With decode saturated, the decode step changed by less than 1\,\%. A hit read back from any
tier reached its first token within \zoTtftAll of a hit in the prefill GPU's own cache~(\secref{sec:eval-overhead}).

\sys needs host memory, a copy path between each GPU and its host, and an RDMA NIC per GPU, and it uses NVLink as an
additional path where the system has one. Because every disaggregated deployment already performs the hand-off, the
design applies to any engine that exposes its pages and its hand-off through hooks.

We implement \sys for TensorRT-LLM~\cite{trtllm} and SGLang over one shared core. At the maximum-throughput point,
\sys served \museAtrY tokens/s per GPU with TensorRT-LLM on a GB300 NVL72 system, \trtOverMc that of TensorRT-LLM without \sys. With SGLang on a Vera Rubin NVL72 system, \sys served \yBest tokens/s per GPU at the maximum-throughput
point, \sglOverNat that of SGLang without \sys~(\secref{sec:eval-e2e}). This SGLang run reached \mcSGLratio of the
prefill bound at that run's hit rate~(\secref{sec:eval-bound}). In a controlled comparison on one deployment, \sys kept
\mcGoodSessRatio{}$\times$ as many sessions within the latency target as a shared store built from our own data
plane~(\secref{sec:eval-ctl}, \tabref{tab:ctl-goodput}). \sys holds a running request's KV once.

This paper makes four contributions:
\begin{itemize}
\item We define the oracle bound as the goal of a KV cache for disaggregated agentic serving. We argue that distinct
capacity bounds how close a system comes to the oracle bound, because the capacity bounds the hit rate and prefill
bounds the throughput. A model that combines these bounds predicts each design's throughput at the latency target
within \mcPred from one constant~(\secref{sec:bound}, \appref{app:model}).
\item We design \sys~(\secref{sec:overview}, \secref{sec:design}), in which the hand-off copy is the single main copy
and one directory manages the HBM and host memory of both phases, with demotion only under memory pressure, read-time
leases, and a placement rule for data, tensor and pipeline parallelism.
\item We define an engine contract of non-blocking hooks and implement it for two engines over one shared core, as an
SGLang plugin that requires no source patch and as a TensorRT-LLM hook interface~(\secref{sec:impl}).
\item We evaluate \sys on two engines and two types of system, with controlled ablations that isolate each
decision~(\secref{sec:eval}).
\end{itemize}

\section{Background and Motivation}
\label{sec:background}

\subsection{Agentic multi-turn serving}
\label{sec:bg-workload}

In an agentic session, each turn appends a tool result or a user message and resends the whole history as one request
to the serving system. We use the AgentX traces~\cite{agentx}, which replay recorded agentic coding sessions with
their think times.
Almost all of a turn is history~(\secref{sec:eval-setup}). With an infinite cache that never evicts~(\secref{sec:bound}), prefill computes only the first turn of each session and the new suffix of every later turn. For
the model of our SGLang deployment~(\secref{sec:eval-setup}), a returning turn reads back about \readBackGB of KV, and the KV of the returning
sessions is of the same order as the total memory of a system. Sessions return after seconds to minutes, so cached KV
is useful only if it survives that long while other sessions' turns arrive.

A prefix is read again almost exclusively after the turn that wrote it has ended. In an offline analysis of a
run with \reuseSessions concurrent sessions, \reuseNextTurn of the reusable prefix tokens were read by the same
session's next turn, which the client sends only after the previous turn has ended. Sub-agents and parallel
branches read the rest. Consequently, when a prefix is read again, its KV
has almost always left prefill and resides wherever decode placed it. A branch that starts while the request it
branched from is still decoding reads that request's KV in decode HBM~(\secref{sec:design-read}). A prefill-side copy
would add only the reads that start during the hand-off itself, \ceilNoPrefill of the infinite-cache hit
rate~(\secref{sec:bound}).

\subsection{Disaggregated serving in a system}
\label{sec:bg-serving}

Disaggregated serving runs prefill and decode on separate GPUs and hands each request's KV from prefill to
decode~\cite{distserve,splitwise,mooncake}. A system runs several prefill and decode instances, each with its
own parallel layout (pipeline stages, tensor parallelism, or attention data parallelism with one KV pool per rank)
and a private KV pool in its GPUs' HBM. Every node has host DRAM shared by its GPUs. Each GPU reaches its own host
over a copy path and all other memory over its own RDMA NIC rail. Some systems also have an NVLink domain that spans
the GPUs and reaches other nodes' hosts~(\tabref{tab:tiers}).

\begin{table}[t]
\centering
\small
\caption{GPU and host memory provide KV capacity, and local copy paths and one-sided network transfers connect them.
NVLink is an optional path. Figures are vendor-published, Vera Rubin from~\cite{nv-vr-nvl72,nv-rubin-blog} and GB300 from~\cite{nv-gb300-nvl72,nv-bwu-blog}.
NVLink and C2C rates are bidirectional and NIC rates per direction. HBM also holds weights and activations.}
\label{tab:tiers}
\setlength{\tabcolsep}{3pt}
\begin{tabular}{@{}>{\raggedright\arraybackslash}p{0.30\linewidth}>{\raggedright\arraybackslash}p{0.27\linewidth}>{\raggedright\arraybackslash}p{0.27\linewidth}l@{}}
\toprule
Memory or path & Vera Rubin NVL72 & GB300 NVL72 & Needed \\
\midrule
GPU HBM, per GPU & 288\,GB HBM4, 19.2\,TB/s & 288\,GB HBM3e, 8\,TB/s & yes \\
Host DRAM (LPDDR5X), per system of 36 CPUs & up to 54\,TB & 17\,TB & yes \\
Copy path to its own host (NVLink-C2C), per CPU and its two GPUs & 1.8\,TB/s & 900\,GB/s & yes \\
NIC, RDMA, per GPU & 1.6\,Tb/s (ConnectX-9) & 800\,Gb/s (ConnectX-8) & yes \\
NVLink, GPU to GPU, per GPU & 3\,TB/s & 1.8\,TB/s & no \\
\bottomrule
\end{tabular}
\end{table}

On both systems, host DRAM adds capacity of the same order as the HBM of all GPUs, which also holds weights and
activations~(\tabref{tab:tiers}). This paper studies HBM and host DRAM, which every GPU node already has. Reading a
prefix back from either memory is far faster than recomputing the prefix in prefill~(\secref{sec:eval-overhead}). The
directory treats any memory as a location with a capacity and a path cost~(\secref{sec:design-demote}).

The paths to these memories differ in bandwidth and in the work they share with decode. Link bandwidths differ by up
to an order of magnitude. Decode GPUs run the decode step of every request, and NVLink transfers share a fabric with the decode collectives. Copies from a GPU to its own host run on the GPU's copy engines, which are separate from the streaming multiprocessors that run the decode step.

\subsection{Where existing caches lose capacity}
\label{sec:bg-loss}

Existing engines cache KV per server, in up to three tiers~(\appref{app:background}), and lose capacity in three
ways~(\figref{fig:problem}).
First, capacity is split by server. Only a server itself can reuse its GPU and host tiers. Under
attention data parallelism, every rank also owns a private KV pool, so a hit depends on where the router sends the session.
Second, the same KV is stored more than once. While a request runs, its KV is in the prefill instance's cache
and on the decode GPU, and writing every turn through to host memory adds a host copy. Each duplicate
takes memory away from other sessions~(\secref{sec:eval-capacity}).
Third, GPU memory is not pooled. The decode GPU frees a request's KV when the request ends, or keeps it for that
decode instance only~\cite{memserve,hicache-pd}. When the KV is freed, the next turn reads it back from host memory
or recomputes it. Prefill HBM is mostly idle between load peaks~(\appref{app:background}).

\begin{figure}[t]
\centering
\includegraphics[width=\linewidth]{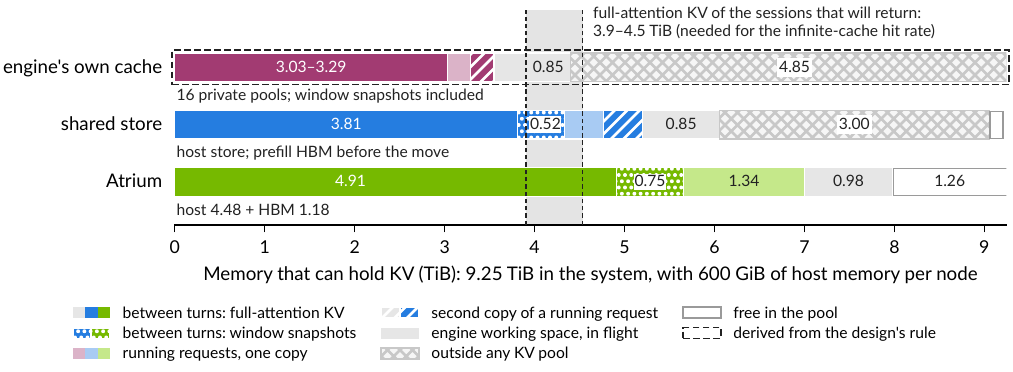}
\caption{Because of duplicates and idle HBM, the shared store holds distinct KV near the low end of the sessions'
working set, and \sys, which keeps one main copy, holds more than the working set. Each bar shows where the memory that can hold KV, \mcSysKV, goes at 600\,GiB of host memory per node and 756 sessions in the controlled
experiments on TensorRT-LLM. The shared store's bar is
\mcShmBarShort shorter because the shared store ran with host arenas that much smaller. \sys's bar and the shared store's
bar are the directory's census over each design's own one-hour run at this load, in which \sys met the target and the
shared store did not. The dashed bar of the engine's own cache follows from its rule. Only the
segments on the left hold sessions between turns. They are full-attention KV and, dotted, window snapshots, which the dashed bar
does not separate. To reach the infinite-cache hit rate, the returning sessions
need \mcWorkingSet of full-attention KV.}
\label{fig:capacity-loss}
\end{figure}

\figref{fig:capacity-loss} shows these losses at 756 sessions on the testbed of \secref{sec:eval-ctl}, whose 32
GB300 GPUs and 600\,GiB of host memory per node give \mcSysKV of memory that can hold KV. To reach the infinite-cache hit rate, the sessions
that will return need \mcWorkingSet of full-attention KV. A cache per server can, by its rule, keep at most
\mcDnatWait in its \mcPools private pools. A shared store kept \mcShmFaSix of full-attention KV
between turns. The directory's census of the shared store's run shows \mcShmRunning of running KV held a second time and 3.00\,TiB of prefill and decode HBM
idle outside the store. \sys, which keeps decode's copy as the only main copy and parks KV in spare prefill HBM, held
\mcAtrGoodFa~(\appref{app:model}).

\subsection{The oracle bound}
\label{sec:bound}

The \emph{KV capacity} of a system is the HBM of every prefill and decode GPU and the host memory of every node,
less the memory that serving needs whether or not it caches anything. The engines need memory for weights,
activations and runtime buffers. The prefill batch in progress needs working space in prefill HBM for the KV that it
fetches from elsewhere in the pool and for the KV of the new tokens that it computes. A KV transfer holds a temporary
second copy while it is in flight, and decode needs space for the KV of the tokens that it generates. None of this
memory can hold KV for other requests. All other memory, including the resident KV of running requests, can serve
any request that reuses it and counts as KV capacity. The \emph{roofline hit rate} is the highest hit rate that one cache with the KV capacity, holding each block once under
a given eviction policy, reaches on a replay of the system's request stream at the system's concurrency. An \emph{oracle} reaches the roofline hit rate with zero overhead,
and its result is the best the system can achieve. We call the oracle's hit rate the \emph{oracle hit rate}. The \emph{oracle
bound} is the oracle hit rate together with the throughput that prefill allows at that hit rate. A cache with unbounded memory
that never evicts reaches the \emph{infinite-cache hit rate}, an upper bound on the oracle hit rate. The two rates are equal when the KV
capacity holds all KV that will be reused. The goal of \sys is to reach the oracle bound. Every decision in
\secref{sec:design} serves one of the goal's two parts.\label{sec:goals}

\paragraph{Roofline hit rate.} The HBM of every prefill and decode GPU and the host memory of every node hold as much
distinct KV as they can. No block is held twice, and the KV of running requests counts as cache. The hit rate and
the throughput at the latency target are then the highest the system's memory allows.

\paragraph{Zero overhead.} Every request uses its KV as if the KV were local, wherever the KV resides.
Neither prefill nor decode pays for the cache. No engine thread waits for the cache, and no forward pass becomes longer.

\paragraph{Throughput bounds.} Three bounds limit throughput on $G$ GPUs. The first bound comes from prefill, which
computes only the tokens that the cache misses. If the prefill instances together compute $C_P$ new
tokens per second and the hit rate is $h$, throughput per GPU is at most about
$C_P/((1-h)\,G)$~(\appref{app:background}). \appref{app:eval} gives the measured rate of one prefill instance.
The prefill work per prompt is proportional to $1-h$, so going from a 95\,\% to a 96\,\% hit rate cuts that work by a
fifth.
The second bound is on the hit rate, which cannot exceed the oracle hit rate. Reaching the oracle hit rate requires that the KV capacity hold each block
once.
The third bound comes from decode and the session loop. Decode throughput is bounded by the batch size and the step
time~(\appref{app:background}). A fixed set of
$S$ sessions issues at most $S/(t_{\mathrm{think}}+t_{\mathrm{TTFT}}+t_{\mathrm{dec}})$ turns per second.

\paragraph{A capacity model.} The bounds combine into a model of how many sessions a system serves within a TTFT
target~(\appref{app:model}). The model's inputs are the distinct KV $D$ a design keeps at rest, the eviction policy's hit rate
as a function of the capacity per session $D/S$, the prompt length and $C_P$. Where the hit rate falls steeply, the largest $S$ that
meets the target is proportional to $D$. Elsewhere, prefill alone sets the largest $S$. At this $S$, throughput per GPU is inversely
proportional to the prompt tokens $U$ that prefill computes per turn, with the same constant for every design on the same
hardware and workload. On the controlled runs of \secref{sec:eval-ctl}, one constant fitted on
\mcFitN runs reproduces their throughput with a residual of \mcResid ($R^2=\mcRtwo$). Fitted without a design's
own runs, the model predicts that design's throughput at the target within \mcPred.

\section{Overview}
\label{sec:overview}

\begin{figure}[t]
\centering
\includegraphics[width=\linewidth]{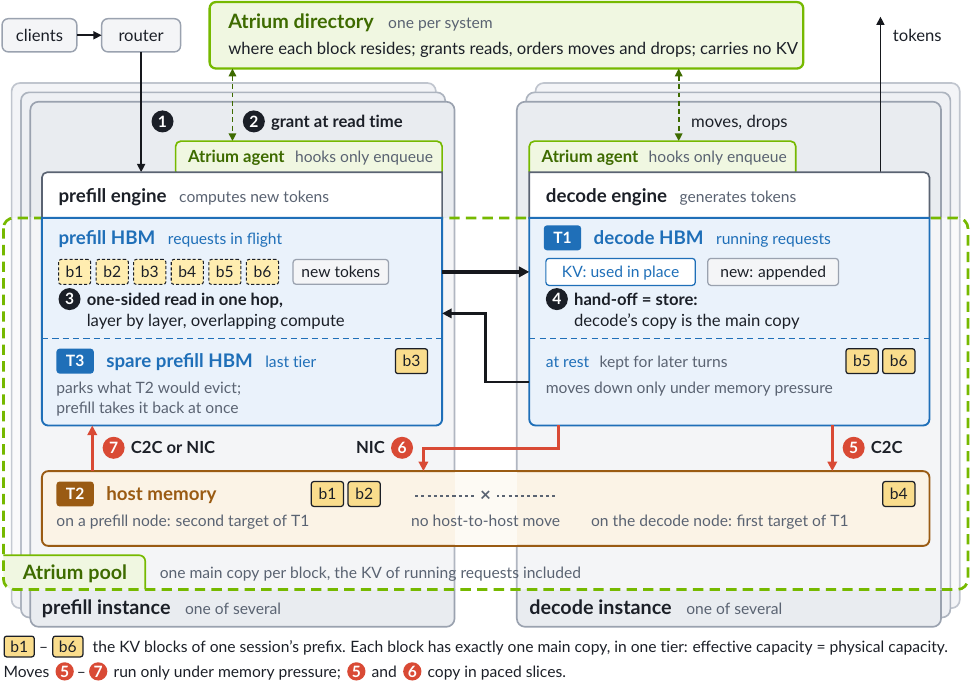}
\input{figures/fig_arch_caption}
\label{fig:arch}
\end{figure}

\sys separates control from data. One directory decides where every block resides and never reads or writes KV bytes.
Agents, which run inside the engines' GPU processes, and movers handle the bytes. The bytes reside in GPU HBM and host
arenas.
\figref{fig:arch} shows the directory and the agents.

\paragraph{Directory.} The directory is one service holding the pool's state and policy. The state comprises the chains of block
keys that identify every prefix, the location of every copy of every block, and the readers' leases. The policy
decides where blocks reside, when they move, and which block to evict when no location has free space. On a request's critical path, the
directory only locates the longest reusable prefix. The directory also issues move and drop orders.

\paragraph{Agent.} An \sys agent runs inside every GPU process of an engine instance (a \emph{rank}), next to the
engine. The engine calls the agent through hooks~(\secref{sec:design-nowait}). The agent's pool thread exchanges
messages with the directory, computes block keys, copies reused prefixes into the engine's pages, keeps finished
requests' pages for the pool and executes the directory's moves and drops.

\paragraph{Movers.} Movers copy bytes over the path the directory chose: copy engines to the GPU's own host,
one-sided RDMA over the NIC to other locations, and NVLink where the system has NVLink~(\secref{sec:bg-serving}). Movers use copy engines and RDMA instead of the GPU's streaming
multiprocessors. Only a conversion between head layouts runs a kernel, on the reader's GPU.

\paragraph{Host arenas.} At start-up, each rank allocates, binds and populates an arena in the host memory local to its GPU and NIC.
The directory assigns arena slots. KV resides only in the HBM and host DRAM of the GPU nodes.

\paragraph{One request.} A turn sends the directory seven messages, from ADMIT at its arrival to GEN\_DONE at its
end, and receives a plan and a grant. No message carries KV.
\secref{sec:design} states the rules behind these messages, and \figref{fig:request} in \appref{app:design} follows one turn step by step.

\begin{table*}[t]
\centering
\small
\caption{Three designs that keep KV beyond its request. Only \sys counts a running request's KV once and lets every server
read decode's copy after the turn. Entries follow each project's documentation. \appref{app:design} describes the designs.}
\label{tab:sharing}
\setlength{\tabcolsep}{3pt}
\begin{tabular}{@{}>{\raggedright\arraybackslash}p{.15\linewidth}>{\raggedright\arraybackslash}p{.18\linewidth}>{\raggedright\arraybackslash}p{.22\linewidth}>{\raggedright\arraybackslash}p{.18\linewidth}>{\raggedright\arraybackslash}p{.20\linewidth}@{}}
\toprule
Design & Shared memory & Ownership and copies & Decode copy after the turn & Engine integration \\
\midrule
Engine tiers + Mooncake store~\cite{mooncake,hicache} & Store's host tier & Per-server trees and store master; up to three copies & Freed & Engine source \\
Decode-side retention~\cite{memserve,hicache-pd} & One decode instance's memory & Per-instance index; prefill and decode copies & Kept for that instance only & Engine source \\
\sys & All GPU HBM and host arenas & One directory; one main copy, other copies reclaimable & Retained main copy & Hooks that only enqueue \\
\bottomrule
\end{tabular}
\end{table*}

\paragraph{Sharing and ownership.} \tabref{tab:sharing} compares \sys with an engine cache backed by a shared store and with decode-side retention. 

\section{Design}
\label{sec:design}

Each decision serves one of the two parts of the goal~(\secref{sec:goals}), the roofline hit rate and zero overhead. For the roofline hit rate, one directory decides for the whole
system~(\secref{sec:design-pool}, \secref{sec:design-evict}), every block has one main copy, which starts as the copy
decode received~(\secref{sec:design-copy}, \secref{sec:design-handoff}), and spare prefill HBM is the last
tier~(\secref{sec:design-ctxpool}). For zero overhead, KV moves only under memory pressure~(\secref{sec:design-demote}),
reads are one-sided~(\secref{sec:design-read}) and the engine never blocks on the pool~(\secref{sec:design-nowait}).
The same rules hold for every attention mechanism~(\secref{sec:design-attn}).
Each subsection states the decision and why the obvious alternative is worse; \appref{app:design} gives details. The \emph{resume point} is the first token prefill computes, and \tabref{tab:terms} defines the pool's terms.

\begin{table}[t]
\centering
\small
\caption{Pool terms. Only main copies count against capacity; plans and grants separate lookup from read-time protection.}
\label{tab:terms}
\setlength{\tabcolsep}{3pt}
\begin{tabular}{@{}>{\raggedright\arraybackslash}p{.22\linewidth}>{\raggedright\arraybackslash}p{.73\linewidth}@{}}
\toprule
Term & Meaning \\
\midrule
Location & Pages changing in lockstep: one GPU pool, a parallel group of pools, or one node's host memory. \\
Chain & Sequence of prefix-linked block keys. \\
Main copy & One retained copy per block, counted against capacity. \\
Secondary copy & Idle copy in free space, not counted as used; reclaimed by relabeling. \\
Unit & Chain tail back to the previous resume point, with any resumable end; moved, offered and dropped whole. \\
Plan and grant & Plan: resume point and prefix locations at arrival. Grant: read-time lease on the current prefix. \\
\bottomrule
\end{tabular}
\end{table}

\subsection{One pool and one directory}
\label{sec:design-pool}

\dpar{Decision.} All GPU KV pools and host arenas form one pool, and one directory records where every
block resides. Each block key hashes the block's tokens and the previous key into 128 bits, so the key identifies the block's whole prefix.
Residency is prefix-closed (a block is resident only if every earlier block of its
chain is), so the longest resident prefix of a prompt of $n$ blocks is found in $O(\log n)$ probes. At arrival, a
request sends its keys once and receives an advisory plan. While queued, the request holds no lock, lease or
pin, so the copies its plan names can move or be dropped~(\secref{sec:design-read}).

\dpar{Why.} With one pool, every prefill GPU can read every resident block, so the hit rate depends on the total capacity of the pool. A cache per server or per rank
splits the capacity of $N$ servers or ranks $N$ ways, so a request hits only if it is routed back to the server that
holds its prefix. Affinity routing gains hits for such caches at the cost of load balance. Per-server tiers in front
of a shared tier fix the size of each tier and keep a duplicate of each demoted block. The cost of one pool is two
round trips, ADMIT and PLAN at arrival and the grant before the read.
The median time from ADMIT to PLAN was \planRTTpfifty~(\appref{app:eval}). No KV byte passes through the
directory.

\subsection{One copy per block, in fixed slots}
\label{sec:design-copy}

\dpar{Decision.} Each resident block has exactly one \emph{main copy}. Any other copy is the source of a lease or a
move, or a secondary copy reclaimed as soon as its space is needed. When decode claims a request, the copy decode received becomes the main
copy and the copy the prefix was read from becomes a secondary copy, so a block in use is never counted twice. A
\emph{flip} is a demotion that relabels the target location's secondary copy as the main copy. Copies occupy
fixed slots the size of the engine's own page, so any page fits any free slot and nothing is compacted.

\dpar{Why.} With exactly one main copy, effective capacity equals physical capacity. Keeping the prefill copy after
the hand-off holds the same bytes twice, and so does writing through to host memory on every turn~(\secref{sec:eval-capacity}). A secondary copy costs
nothing at rest, and while it exists a demotion to its location is a flip. Once its space is reused, the secondary copy is gone,
and the demotion copies the block.

\subsection{The hand-off is the store}
\label{sec:design-handoff}

\dpar{Decision.} Disaggregated serving already moves each prompt's KV from prefill to decode (\figref{fig:arch},
\stepmark{4}). \sys makes the copy that decode receives the main copy. Prefill keeps no copy of the KV it hands off. Prefill reports the new
blocks when it finishes (PREFILL), and the decode rank registers a claim when the pages land (CLAIM), in either order.
Once both messages have arrived, the directory makes the decode copy the main copy of the whole prefix in one step,
so the hand-off never creates a second main copy. When the request ends, its pages stay in decode HBM at rest, so storing
the turn moves no bytes.

\dpar{Why.} During a turn the decode GPU already holds the request's KV, so a decode-side main copy avoids the duplicate
that a main copy in prefill or host memory would create while the request runs on decode. At the hand-off, a turn moves only the bytes that serving already moves. Under memory pressure, demotion moves bytes
later, off the request path. A prefill-side write-back to a host
cache adds one transfer per turn and keeps a duplicate. A store that also reads from decode's copy gains read sources but no
distinct capacity, because the decode HBM it reads holds a duplicate of the store's main
copy~(Proposition~\ref{prop:capacity}, \appref{app:model}). Handing off only the new suffix saves bytes only if the
next turn returns to the decode rank that holds the history, so that rank's HBM becomes a private cache again.
Keeping no prefill-side copy loses almost no hits~(\secref{sec:bg-workload}). A decode-side main copy can also keep,
at no byte cost, the KV of the tokens decode generated, which on our traces are \genShare of the tokens a follow-up turn adds to its prompt.
A prefill-side cache has this KV only if decode sends it back~\cite{memserve}.

\subsection{Off-path demotion, only under memory pressure, in paced slices}
\label{sec:design-demote}

\dpar{Decision.} KV stays in place until its location is under memory pressure. Each location has a low and a high
watermark of free memory. Decode HBM demotes below 10\,\% free and stops at 15\,\%, a band that absorbs a burst
of new requests without slowing decode. Host memory keeps 2\,\% to 4\,\% free~(\secref{sec:design-ctxpool}).
Each rank's free-memory report includes the pages its engine will allocate next, so the
directory keeps free space above that demand instead of reacting after an allocation fails. A location below
its low watermark demotes its lowest-value blocks at rest, each to the allowed target that has free space at the
lowest path cost, until it reaches its high watermark. The \emph{path cost} weighs each byte by how much moving it can slow
the busy GPUs on its path~(\secref{sec:bg-serving}). The path cost is highest for NVLink out of a decoding GPU, although that link
is the fastest. A decode GPU therefore demotes first to its own node's host memory over C2C~(\figref{fig:arch},
\stepmarkw{5}). When that host memory is full, the GPU demotes from its HBM over its NIC to the prefill node with the
most free host memory~(\stepmarkw{6}). Each demotion is a single transfer, and \sys never moves KV from one host memory to another.

Copies to host memory share the copy engines with the engine's own small copies. \sys therefore copies in small slices
at a bounded rate of 5\,GB/s per GPU, at which the decode step stayed within the microbenchmarks' noise
floor~(\appref{app:eval}). Under steady memory pressure, a decode GPU demotes KV at the rate at which new KV arrives on
that GPU. A decode GPU that lacks pages does not wait for a demotion, because the directory \emph{offers} each GPU the
units that the GPU may drop on its own. An offer lists the GPU's secondary copies first, then its idle main-copy tails,
then its units with the lowest value.

\dpar{Why.} A block is moved at most once while it resides in a tier, and demotion adds no work to the decode step. Offloading after every
turn moves bytes that the next turn would have read from the GPU. Demoting over the network first spends the bandwidth
that prefill reads need. One rank's bulk copy stalls every rank of an attention-data-parallel instance at the next
collective. In the pacing microbenchmark, an unsliced copy of scattered pages lengthened a synthetic decode step by
\pacingUnslicedAbs~(\appref{app:eval}).

\subsection{Prefill HBM is the pool's last tier}
\label{sec:design-ctxpool}

\dpar{Decision.} A prefill GPU needs its KV pool only for requests in flight, and the space that these requests take rises and falls with the prefill load. \sys
makes spare prefill HBM the pool's last tier~(\figref{fig:arch}, \stepmarkw{7}). Only KV that host memory would evict
enters this tier. Host memory keeps 2\,\% to 4\,\% free. Below 2\,\% free, the directory copies the units a host would evict next
into the lowest-value places in the spare HBM of all prefill instances until 4\,\% is free again, and drops the KV
displaced from those places. The copy in prefill HBM becomes the main copy and the host copy a secondary
copy~(\secref{sec:design-copy}). The host copy stays readable until a host write needs its space, and that write reclaims it at once.
A prefill engine that needs pages takes the lowest-value parked pages. Parked KV is discarded in place and no reserve
is kept, so the engine gets its pages in the same pass. The instance
holding parked KV uses it in place, and another instance reads it under the check of \secref{sec:design-read}. Decode GPUs never
demote into prefill HBM, and prefill keeps no copy of the KV it computed.

\begin{figure}[t]
\centering
\includegraphics[width=0.62\linewidth]{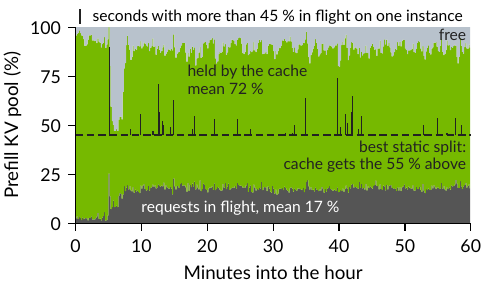}
\caption{Prefill HBM over one hour at 1,700 sessions, as shares of a prefill instance's KV pool, averaged over the five
prefill instances: requests in flight, KV held by the last tier, and free pages. Above the dashed line is the cache
region of the best static split.}
\label{fig:phbm-elastic}
\end{figure}

\dpar{Why.} With this tier, the pool spans every memory that can hold KV. The space that running prefills need changes
with the work in flight, so a static split of prefill HBM must keep free space for the peak. In one measured hour, requests
in flight took \phInflightMean of a prefill instance's KV pool on average and up to \phInflightPeak, and the best
static split we ran gave the cache \phStatic. Used elastically, prefill HBM left \phFreeMean of the pool to the cache on average,
\phFreeGain more than the static split, and the tier held \phHeld, \phHeldGain more~(\figref{fig:phbm-elastic}). The directory copies a host's next victims ahead, inside the host's free buffer, so no host write waits for a copy.
The host copy also stays readable until its space is needed, so host memory holds the same blocks as without the tier
and the tier only lengthens the lifetime of KV. Demoting parked KV to host memory when prefill needs the pages moves the coldest bytes twice and
makes a pass wait for a copy. Without this tier, the controlled runs under memory pressure served less and missed the latency
target~(\appref{app:ctl}). \appref{app:eval} gives a microbenchmark and trace replays.

\subsection{Global eviction}
\label{sec:design-evict}

\dpar{Decision.} The directory evicts for the whole system. It ranks every unit in every location, including the KV
parked in the last tier, in one order under one policy. The pool evicts only when no allowed target has free space,
and then it evicts the unit that ranks lowest in the whole system. The KV that host memory would evict moves to the
lowest-ranked places in spare prefill HBM, and the system drops the KV displaced from those
places~(\secref{sec:design-ctxpool}). Offered drops~(\secref{sec:design-demote}) are the one local exception.
\appref{app:design} gives the placement and eviction loop in steps.

\dpar{Why.} Existing caches evict per cache. An engine evicts from its own GPU and host tiers, and a store behind the
engines evicts only the blocks that it holds, so the evicted block ranks lowest in one cache while blocks that rank
lower stay in another. With one order, the block evicted anywhere is the lowest-ranked block of the system, and the
pool behaves as one cache of its total capacity under the chosen policy, which is how \secref{sec:bound} defines the
oracle hit rate. Ranking uses quantities the directory tracks and runs nothing on engine threads.

\dpar{Eviction by value per byte.} The value order ranks a unit $u$ of age $a_u$ by its value
$v(u) = R(a_u)\,T_{\mathrm{pf}}(u)/B(u)$, where $R(a)$ is the share of observed reuses whose prefix had been idle
longer than $a$, $T_{\mathrm{pf}}$ is the prefill time that reusing the unit saves, and $B$ is the number of bytes the
unit holds. Least-recently-used is the special case $v(u) = -a_u$. \sys supports several policies, among them recency,
recency with age classes and the value order, and a deployment chooses the policy that fits its workload.

A policy can also adapt at run time without prior knowledge of the workload. Because some sessions end without
returning, the adaptive value order also uses a unit's idle time. The \emph{dead age} is the idle time beyond which a
unit is evicted first. The directory estimates the dead age at run time from the sessions the pool serves. Every request end opens an
idle episode, and every lookup that matches a prefix closes the prefix's episode at its idle age. The directory
counts every idle episode because an estimate from hits alone is biased. Only prefixes that the policy keeps long
enough can be hit, so an estimate from hits converges to the idle ages of the prefixes that the policy already keeps.
An estimate counted over every idle episode does not depend on the policy. Until the estimate is trusted, no unit is declared dead.

Recency eviction ranks units by age alone, so it ranks a unit that is costly to recompute like a cheap unit of the same age. In the controlled runs, evicting by value instead was the first step within the latency target,
and the adaptive dead age kept pace with idle-age constants fitted to the workload~(\secref{sec:eval-ctl}).

\subsection{Read ahead: one-sided reads, layer by layer}
\label{sec:design-read}

\dpar{Decision.} A plan names, for each part of a prefix, the copy with the lowest path cost to the
reader~(\figref{fig:arch}, \stepmark{3}). The candidates are KV parked in the spare HBM of the reader or of a peer
prefill GPU, the reader's own host over C2C, another node's host memory, and a decode GPU over that GPU's NIC rail. A
decoding GPU therefore sends no bytes over NVLink. The reader pulls the bytes, and the owner's engine takes no part in
the read.

A layer's KV is needed only when the forward pass reaches that layer, so the read runs layer by layer ahead of
compute. A reader
fetches only the layers it computes. When prefill schedules a batch, it posts the reads of all those layers at once,
in layer order. With \emph{read-ahead}, the reads of the next batch start while the current batch computes. Before
each layer, the pass waits on the GPU for a flag that the layer's reads set when they land,
and no CPU thread waits for the bytes.

A main copy in decode HBM is read in place, even while its request is decoding, without a pin or a message to decode. Before decode
frees pages, by a retract or an offered drop, decode advances the pages' counter. The reader checks the counter with one small read after
its bytes land, and a mismatch makes only that read a miss~(\appref{app:design}). Because any prefill GPU reads any copy one-sided and ahead of compute, a hit does not depend on where a request runs, so the router only balances load. A
whole-prompt hit read back from any tier reached its first token within \zoTtftAll of a hit in the prefill GPUs' own
cache~(\secref{sec:eval-overhead}).

A lease is held only during the read~(\figref{fig:arch}, \stepmark{2}). Before reading, prefill sends ACQUIRE
for its plan. The directory resolves the keys again against its current state, in one step, and leases the longest
contiguous prefix that still exists, at each block's current location. The directory neither moves nor drops a leased
copy until the reader reports LANDED or the lease reaches its bound~(\appref{app:design}).

\dpar{Why.} Reads occupy NICs and copy engines, and the forward pass occupies the SMs, so a layer waits only if its KV
lands after the pass reaches it. Let one layer of a batch hold $Cb$ bytes of cached KV, read over a path of bandwidth
$B$, and let the pass spend $c$ on that layer. Reads posted in layer order land one layer every $Cb/B$. If
$Cb/B\le c$, every layer's KV lands before the pass needs it, except the first layer's, and read-ahead hides the
first layer as well. The slowest path is one NIC rail, and the condition held there
at the 99th percentile~(\secref{sec:eval-overhead}). Landing the whole prefix first would serialize the read with the
request's own compute. Letting
the owner push the bytes involves the owner's engine. Pinning a running request's pages puts a round trip to decode on every such read. A block that is gone at the grant costs the prefill
of the part it would have saved and never yields a wrong byte.

\subsection{The engine never waits for the pool}
\label{sec:design-nowait}
\label{sec:design-own}
\label{sec:design-module}

\dpar{Decision.} Engine threads never block on the pool. Every hook is a \emph{non-blocking hook}: it only enqueues an
entry or reads local state, without I/O or a lock, and the pool thread does everything else. \sys allocates no GPU
memory for KV. The pages it keeps are the engine's own, borrowed through the engine's allocator and returned as soon as the
engine lacks pages. The engine therefore keeps its own allocator, scheduler, parallelism and hand-off.

The contract with an engine is small: the messages of \secref{sec:overview} and hooks at six stages of a request's
path (arrival, scheduling, end of prefill, receipt of the hand-off, a page shortage, release). An adapter maps the
hooks onto the engine's own extension points~(\secref{sec:impl}).

\dpar{Why.} A synchronous lookup on the engine thread adds the directory's latency, including its tail, to every admission.
A global lock lets one slow decision stall every rank. Because the pages stay with the engine, a new engine needs an
adapter rather than a new cache, and an engine with \sys switched off runs unchanged. Under load, the hooks
took \hookShare of the decode scheduler thread's time~(\appref{app:eval}). \appref{app:design} gives the ownership of copies
and the ordering of drops and reads. \secref{sec:eval-overhead} measures the effect of the whole pool on a saturated
decode step.

\section{Implementation}
\label{sec:impl}

\subsection{Core and adapters}
\label{sec:impl-core}

\sys comprises an engine-independent core and two engine adapters. The core implements every decision of
\secref{sec:design}: the directory and its service, the movers, and the block-layout description. Both engines run the
same core, about \locShared lines of Python with native helpers for the movers. An adapter only
maps one engine's KV pools, request life cycle and parallel layout onto the six hook stages of
\secref{sec:design-module}. NIC transfers are one-sided RDMA reads and writes through NIXL~\cite{nixl} over UCX~\cite{ucx}.

\paragraph{Adapters.} The SGLang adapter (\locSGL lines) uses SGLang's plugin system and requires no source patch.
The TensorRT-LLM adapter (\locTRT lines) uses a KV hook interface in TensorRT-LLM~\cite{trtllm} with nine required
and seven optional callbacks, whose call sites take about 220 lines in the engine. \appref{app:status} lists what each
adapter does at each hook.

\subsection{Attention-specific handling}
\label{sec:design-attn}

Attention mechanisms differ in how a block is laid out and where a prefix can resume. \sys handles all of them with
four rules, and \appref{app:design} gives the details for each mechanism.

\begin{itemize}
\item \emph{One description for every mechanism.} \sys describes a block by its layers, KV heads and bytes per head
and token, and a location by the heads that each of its processes holds. The directory, the units and the eviction
order do not depend on the attention mechanism.
\item \emph{One layout per location.} A location holds each block in one layout. A reader whose layout differs, such
as a prefill instance whose tensor-parallel size differs from decode's, gathers the slices into a staging buffer on
its own GPU and converts them into its own layout, with one gather and one scatter at HBM bandwidth. On one Vera Rubin
GPU, the gather of a 128k-token prefix of \stgBytes took \stgGather and the scatter \stgScatter between
tensor-parallel sizes 4 and 8. Multi-head latent attention needs no conversion, because every member holds a layer's whole per-token cache, the
compressed latent and the decoupled positional key~\cite{deepseekv2}.
\item \emph{Resume only where the state was saved.} A layer with windowed or recurrent state, such as sliding-window
attention or linear attention, cannot resume from blocks alone. \sys saves that state at \emph{resumable ends}: at
every prompt end and at branch points, where a request's prefix leaves a stored chain. A sub-agent or a parallel
branch then resumes where it left the shared prefix. On a model with sliding-window layers, turning branch-point
snapshots off lowered throughput by \museForkOffB to \museForkOffA~(\appref{app:muse}).
\item \emph{State and blocks as one unit.} A unit is a chain's tail back to the previous resume point together with
its resumable end. The directory values, demotes and evicts the state and the blocks it needs as one unit and counts
the state once.
\end{itemize}

\subsection{Parallel layouts, retracted requests and failures}
\label{sec:design-layout}
\label{sec:design-retract}
\label{sec:design-fail}

\dpar{Layouts.} A group whose processes each hold a part of every block is one location, represented by a leader. The
members of an attention-tensor-parallel instance and the stages of a pipeline-parallel prefill instance are such groups. A
tensor-parallel decode instance is read member to member, and its main copy stays on the decode side in the decode
layout~(\secref{sec:design-handoff}). \secref{sec:design-attn} describes how blocks of each attention mechanism
are laid out, converted and resumed.

\dpar{Retracted requests.} A decode retraction frees a running request's pages under memory pressure. \sys leaves retracts to the engine. The counter voids any read that overlapped the
freeing~(\secref{sec:design-read}), and the retracted request is recomputed.

\dpar{Failures.} Because residency is prefix-closed, a loss shortens chains without corrupting them. A main copy whose
location can no longer keep it is demoted again, with bounded retries. A rank that loses contact with the directory runs as the plain
engine, and serving continues through a restart of the directory, which empties the pool~(\appref{app:design}).

\section{Evaluation}
\label{sec:eval}

We answer five questions. (1)~Does \sys raise serving throughput on two engines, against the best published and
measured alternatives~(\secref{sec:eval-engines})? (2)~On one deployment, how much more does \sys sustain within a
latency target than a shared store and the engine's own cache, and what does each decision
contribute~(\secref{sec:eval-ctl})? (3)~Does distinct capacity raise the hit rate as the capacity argument
predicts~(\secref{sec:eval-capacity})? (4)~How far is \sys from the oracle bound~(\secref{sec:eval-bound})?
(5)~What does the pool cost the engines, and are its reads correct~(\secref{sec:eval-overhead},
\secref{sec:eval-correct})?

\subsection{Setup}
\label{sec:eval-setup}

\paragraph{SGLang deployment.} The SGLang runs with \sys use nine nodes (36 GPUs) of one Vera Rubin NVL72 system~(\tabref{tab:tiers}). KV memory comprises the prefill KV pools (\capPHBM), the decode KV pools (\capDHBM) and host arenas on
the decode nodes (\capDHost) and the prefill nodes (\capPHost), \capTotal in all with the arenas of the
\sessThirteen-session configuration. \figref{fig:capacity} gives the sizes for the \sessSixteen-session configuration.
The model is GLM-5.2 with NVFP4 weights and a draft head for speculative decoding.

\paragraph{TensorRT-LLM deployment.} The TensorRT-LLM runs use GB300 NVL72 systems~(\tabref{tab:tiers}). The controlled experiments~(\secref{sec:eval-ctl}) use 32 GPUs in
eight nodes: sixteen single-GPU prefill instances and one decode instance with attention data parallelism and expert
parallelism over sixteen GPUs. The runs of \figref{fig:pareto} (left) use 4 to 24 prefill and 16 to 48 decode GPUs.
KV memory comprises the prefill and decode KV pools and host arenas on every node, \ctlHostAuto of arenas over the eight nodes
of the controlled experiments. The model is Muse Spark, a mixture-of-experts model with sliding-window and
full-attention layers and a draft model for speculative decoding.

\paragraph{\sys configuration.} \appref{app:eval} gives the configuration of the runs with \sys. In the one-hour run at \sessBest sessions, prefill HBM is the last tier, prefill reads a request's KV
when the scheduler picks the request, and the directory evicts by the return density that it measures.

\paragraph{Workload and metrics.} We replay the AgentX traces~\cite{agentx} as a fixed number of concurrent
sessions (the \emph{sessions} of a run) with the recorded think times. Each configuration warms up and is then measured
over a one-hour window. The client caps a session's idle time at \idleCap. \emph{Throughput} is
input plus output tokens per second over the scored window, divided by the run's GPU count. \emph{Per-user speed} is a request's output tokens per second; we report the speed that nine requests in ten met or exceeded (P90). The number of sessions trades one metric against the other, so we compare systems at equal per-user speed on the plane of both~(\figref{fig:pareto}) or by goodput under a latency target~(\secref{sec:eval-ctl}).
\emph{Hit rate} is the share of input tokens that were not computed. In the 1,400-session run, a turn carried
\nInputPerTurn input tokens on average, of which \nNewPerTurn were computed.

\paragraph{Compared results.} For GLM-5.2 on Vera Rubin NVL72~(\figref{fig:pareto}, right), the \emph{published best result} is
the TensorRT-LLM curve, the only result for Vera Rubin NVL72 that SemiAnalysis publishes on the benchmark's public
dashboard~\cite{agentx}, as listed on \pubCheckDate. \emph{SGLang without \sys} comprises the \glmBeforeN non-dominated one-hour runs without \sys
from the SGLang work on Vera Rubin NVL72 with SGLang's hierarchical cache, HiCache~\cite{hicache}, and a third tier of host memory behind HiCache.
\emph{Our best} comprises the nine one-hour runs with \sys, in seven rows of \tabref{tab:e2e}, and, at higher
per-user speeds, the non-dominated one-hour runs without \sys. \appref{app:eval} gives the configuration and
selection of the two SGLang sets. For Muse Spark on GB300
NVL72~(left), the \emph{published best result} is the non-dominated set of the SGLang and TensorRT-LLM results for GB300 NVL72
on the same dashboard, as listed on \pubCheckDate. \emph{Our best} comprises one-hour runs with \sys under adaptive or recency
eviction~(\secref{sec:design-evict}). \emph{TensorRT-LLM without \sys} is the same engine with the Mooncake store~\cite{mooncake} in place of \sys, at each point its best run.

\paragraph{Controlled arms.} The \emph{engine's own cache} is
TensorRT-LLM without \sys, with block reuse in each prefill server's HBM, a host tier per prefill server and session
affinity routing.
The \emph{shared store} uses \sys's data plane with the prefill copy as the main copy and a shared host pool.
We measure the Mooncake store separately~(\figref{fig:pareto}). \sys evicts by value per byte and estimates the dead age at run time without a workload
prior~(\secref{sec:design-evict}). \emph{\sys, benchmark-tuned} uses idle-age constants fitted to the AgentX workload. A \emph{landing} copies a stored prefix
into a prefill GPU's pages before the request's prefill runs. When no page is free, the landing either waits for free space or is given up after 30\,s
and its prompt recomputed. Each result names its landing setting. \emph{Goodput} is the highest measured throughput with a P90 TTFT within 10\,s.

\paragraph{Run variability.} On SGLang, two one-hour runs
of the same configuration differed by \noiseHour, their 10-minute segments by up to \noiseSegment, and three runs at
\sessThirteen sessions fell within \yAtrThirteenSpread of each other. On TensorRT-LLM, two runs of the benchmark-tuned arm differed by
\ladTunedRepeat.

\subsection{End to end on two engines}
\label{sec:eval-e2e}
\label{sec:eval-engines}

\sys raises serving throughput on both engines.

\begin{figure}[t]
\centering
\includegraphics[width=\linewidth]{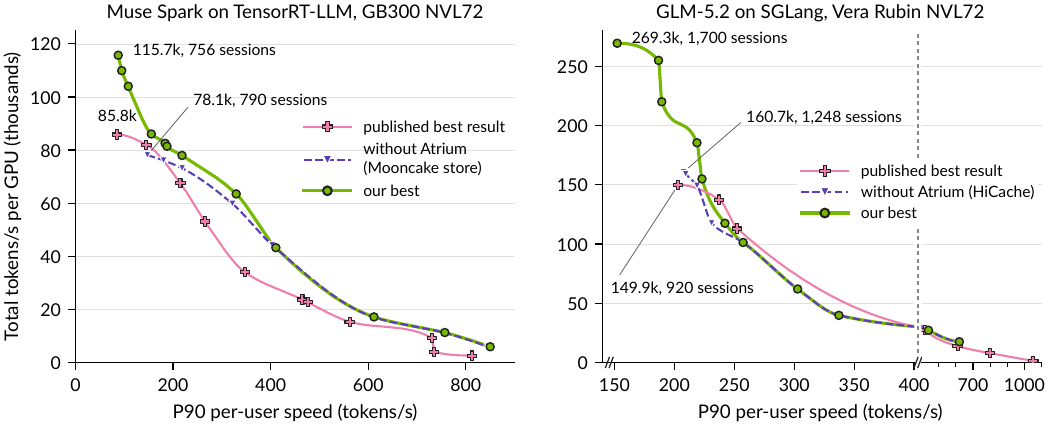}
\caption{The shared core raises serving throughput on both engines.
Throughput per GPU against P90 per-user speed, one-hour windows. Each panel shows three curves, defined in \secref{sec:eval-setup}: the published best result, the engine without \sys, and our best.
SGLang with \sys uses 20 prefill and 16 decode GPUs; \tabref{tab:e2e} records the repetitions.
The published best results are the highest that SemiAnalysis publishes for each platform on the benchmark's
dashboard, as listed on \pubCheckDate. Left: Muse Spark on TensorRT-LLM, GB300 NVL72 (\museShownPub published points, \museShownMc Mooncake-store runs,
\museShownAtr runs with \sys). Right: GLM-5.2 on SGLang, Vera Rubin NVL72. From \xJoin tokens/s per user upward, our best coincides
with SGLang without \sys. The right panel's horizontal axis starts above 0 and is compressed above 400 tokens/s. The
other axes are linear from 0. The number of GPUs differs from point to point. The right panel's published best result is
listed on the dashboard under GLM-5.3; the SGLang sets ran GLM-5.2.}
\label{fig:pareto}
\end{figure}

On TensorRT-LLM~(\figref{fig:pareto}, left), the maximum throughput with \sys was \trtOverMc that of the Mooncake
store. The highest point with \sys served \museAtrY tokens/s per GPU at \museAtrX tokens/s per user, with
\museAtrSess sessions on \museAtrGpus GPUs and a P90 TTFT of \museAtrTTFT. The highest point of the Mooncake store
served \museMcY at \museMcX tokens/s per user with \museMcSess sessions. The published best result served \musePubY at
\musePubX with \musePubSess sessions. At equal per-user speed, \sys served \museAtrMidY at
\museAtrMidX against the Mooncake store's \museMcMidY at \museMcMidX. From about \museJoin tokens/s per user upward,
the two curves coincide (\museAtrHiY at \museAtrHiX against \museMcHiY at \museMcHiX). With recency
eviction~(\appref{app:muse}), the highest point with \sys was \museLruY at \museLruX.

On SGLang~(right), \tabref{tab:e2e} lists the runs with \sys. The published best result, from TensorRT-LLM, reaches \yPub tokens/s per
GPU at \xPub tokens/s per user (\sessPub sessions). The highest point of SGLang without \sys is \ySGL at \xSGL
(\sessSGL sessions on \gpusSGL GPUs, P90 TTFT \ttftSGL).

With \sys, SGLang's throughput rose with the number of sessions from \yAtrThirteen tokens/s per GPU at
\sessThirteen sessions, while the P90 per-user speed stayed between \xAtrFifteenFifty and \xAtrThirteenHi tokens/s. The
\sessBest-session run served \yBest tokens/s per GPU at a P90
per-user speed of \xBest tokens/s, with a P90 TTFT of \ttftBestPninety (median \ttftBestPfifty) and a hit rate of \hitBest,
and completed \reqBest requests without an error. This maximum throughput is \sglOverNat the highest point of
SGLang without \sys.

\subsection{Controlled comparison on one deployment}
\label{sec:eval-ctl}

\sys delivered \ctlOverNat the goodput of the engine's own cache~(\appref{app:ctl}). The goodput of \sys was \ctlOverShm that of the shared store.
Every arm serves Muse Spark with FP8 KV in 32-token pages on the same 32 GB300 GPUs, 16 for prefill and 16 for decode.

\paragraph{\sys keeps \ctlSessAtr sessions within the target, the baselines \ctlSessBaseLo to \ctlSessBaseHi.}
The two \sys arms had the highest mean goodput, at the most
sessions~(\figref{fig:goodput} in \appref{app:ctl}). With full host memory, the mean goodput was
\ilThreeAutoMean tokens/s per GPU at 756 sessions for \sys, \gpAtr at 756 sessions for the benchmark-tuned \sys,
\gpShmAutoMean at 525 to 600 sessions for the shared store, and \gpNat at 450 sessions for
the engine's own cache. The order of the arms holds under a 5\,s target and on the second half of the hour
alone~(\appref{app:ctl}).

\begin{figure}[t]
\centering
\includegraphics[width=\linewidth]{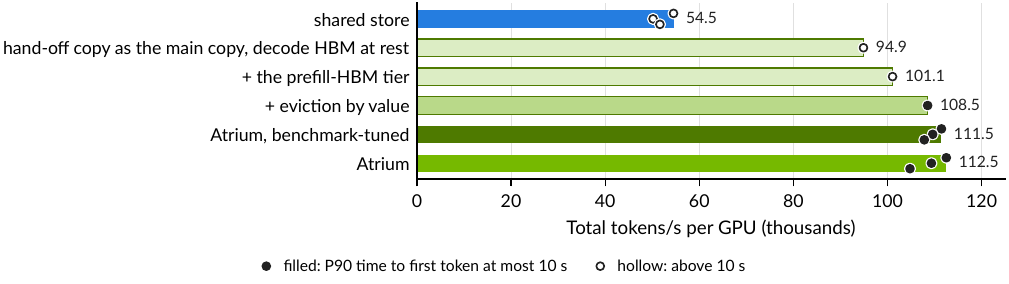}
\caption{Retaining the hand-off copy gives the largest throughput gain; value-based eviction brings the ladder
within the 10\,s P90 TTFT target. Steps from the shared store to \sys at 756 sessions and 600\,GiB of host memory per node, every arm waiting
for free space. Markers show individual runs.}
\label{fig:ablation}
\end{figure}

\paragraph{Structure gives most of the gain.} The structure of \sys raises goodput \fctStructAuto{}$\times$ with
either eviction policy, and the benchmark-tuned eviction raises it \fctEvictAuto{}$\times$ on either structure~(\appref{app:ctl}). In \figref{fig:ablation}, every arm ran 756 sessions at 600\,GiB per node
with landings that wait for free space, and each step raised throughput. The largest step,
keeping the hand-off copy as the main copy with decode HBM holding KV at rest, raised throughput from
\ldwShm to \ldwLThree tokens/s per GPU. Evicting by value instead of by recency reached \ldwVZero and was the first step
within the latency target.

\paragraph{Eviction without workload knowledge.} The adaptive value order kept pace with idle-age constants fitted to
the benchmark when the client's idle cap moved away from \idleCap. The benchmark-tuned constants are fitted to the AgentX workload, whose client caps idle time at \idleCap, and \sys uses no workload-specific constant. Both
arms ran 756 sessions with 600\,GiB of host memory per node and with landings that give up. The dead age that
\sys estimated settled just above each cap we set, at \deadAgeThree, \deadAgeSix and \deadAgeTwelve for caps of 300,
600 and 1,200\,s. At the 600\,s cap, \sys served \ilThreeOosA tokens/s
per GPU against \oosAtr for the tuned arm, and at 1,200\,s \gTwelveIL against \gTwelveTuned, every run within
the target. The dead age~(\secref{sec:design-evict}) accounts for the gain over eviction by value without idle ages.
At the 300\,s cap with landings that wait, \sys served \dwBeforeAtr and eviction by value without idle ages
\dwBeforeVZero in minutes 10 to 20, before a dead age was in force. In minutes 30 to 60, \sys served \dwAfterDiff more
than eviction by value without idle ages~(\appref{app:ctl}, \figref{fig:ctl-evict}).

\subsection{Capacity and hit rate}
\label{sec:eval-capacity}

Distinct KV capacity raises the hit rate, and decode HBM contributes reusable session history.

With \sys, the 36-GPU SGLang deployment held under \dupAfter of KV twice at \sessThirteen sessions, and running
requests kept \runningOnHost in host memory. A run that kept a host copy of every running request held \dupBeforeMean
twice, \dupShareSGL of the memory that can hold KV. A census \capSnapDelay after the \sessSixteen-session one-hour
run, with no intervening traffic, found \sixMain of main copies in decode HBM and in the host memory of both kinds of
node and \sixPHBM of secondary copies in prefill HBM~(\figref{fig:capacity}, \appref{app:eval}).

In a one-hour run at \sessThirteen sessions on the same 36-GPU layout, the measured hit rate was \hitHour,
\orcShareThirteen of the oracle hit rate of \orcHitThirteen~(\secref{sec:bound}); the infinite-cache hit rate was \hitCeil. On a
second Vera Rubin NVL72 system, the measured hit rate was \hitHourB, \orcShareThirteenB of the oracle hit rate of
\orcHitThirteenB; the infinite-cache hit rate was \hitCeilB.
On TensorRT-LLM with recency eviction and 16 prefill and 16 decode GPUs, cutting host memory to 75 and 50\,\% moved the load at which the P90 TTFT reaches \museTarget from \hcKneeFull to
\hcKneeSeventyFive and \hcKneeFifty sessions. Before the runs, capacity with HBM counted predicted \hcPredSeventyFive and \hcPredFifty,
and host memory alone \hcHostOnlySeventyFive and \hcHostOnlyFifty~(\appref{app:muse}).

\paragraph{KV at rest on decode GPUs.}
\label{sec:eval-ablation} Keeping the KV of finished requests in decode HBM as the main copy, together with
larger host arenas, raised the hit rate from \hitNoRest to \hitRest at 1,300 sessions. On TensorRT-LLM at
\museLruSess sessions, decode HBM held \trkDecHBM of the \trkTotal of distinct KV. With decode HBM outside the pool,
the best run within the target served \hoBestOwn less than the best run with decode HBM in the pool~(\appref{app:muse}).

\subsection{Distance to the oracle bound}
\label{sec:eval-bound}

On both engines, the runs of this section reached hit rates close to their oracle hit rates, and prefill bounds the throughput at each of these hit rates.

The one-hour, 36-GPU SGLang run at \sessBest sessions served \yBest tokens/s per GPU, \mcSGLratio of the prefill bound at the run's hit
rate~(\secref{sec:bound}, \appref{app:model}). Prefill was the bottleneck stage: the first prefill stage ran its forward pass
\pForwardHour of the hour and computed the tokens the cache missed. The run's hit rate was
\hitBest, \orcShareBest of the oracle hit rate of \orcHitBest under the run's eviction by value; the infinite-cache hit
rate was \hitCeilBest. The two runs at \sessThirteen sessions reached \orcShareThirteen and \orcShareThirteenB of their
oracle hit rates~(\secref{sec:eval-capacity}). On TensorRT-LLM, the twelve recency-eviction runs of \tabref{tab:muse-lru}
reached \orcShareTrt of their oracle hit rates under recency eviction; at \museLruSess sessions the hit rate was
\museLruHit against \orcHitTrt~(\appref{app:muse}).
Every point of hit rate the pool recovers saves prefill work on the bottleneck stage.

\subsection{Overheads}
\label{sec:eval-overhead}

Pool reads stay within \zoTtftAll of local-hit TTFT, and the decode-step change stays below 1\,\%.

\begin{figure}[t]
\centering
\includegraphics[width=\linewidth]{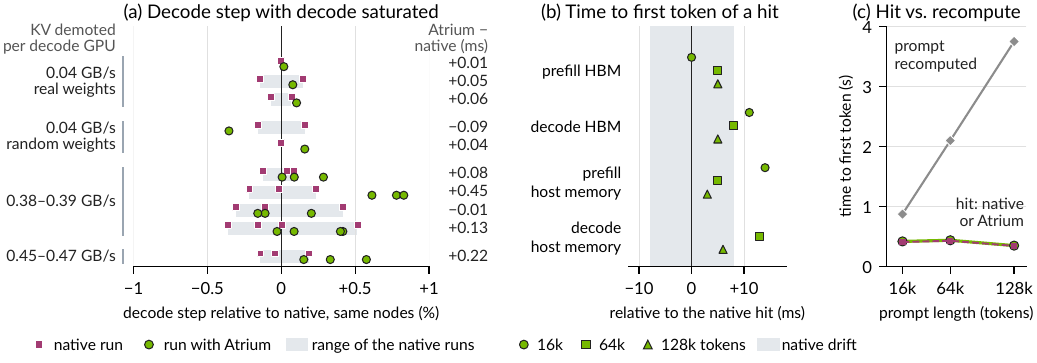}
\caption{Pool reads stay within \zoTtftAll of local-hit TTFT, and the decode-step change stays below 1\,\%.
GLM-5.2 on SGLang on GB300, one prefill node with four pipeline stages and one decode node with four GPUs, \sys against the
native engine, the same engine without \sys, on the same pair of nodes. (a)~Decode step with decode saturated: the median step of every run,
relative to the mean native step on the same nodes, over 240-second windows. Rows are pairs of nodes, grouped by the rate at which the arms with \sys
demote KV (\zoAgxRateGPU is the rate of the one-hour AgentX run). The number at the right is the mean difference.
(b)~Median time to first token of a whole-prompt hit read back from each tier, relative to a hit in the prefill
GPUs' own cache, one request at a time, for prompts of 16k, 64k and 128k tokens. Decode host memory was not
reached at 16k. (c)~The medians of (b) against recomputing the prompt.}
\label{fig:overhead}
\end{figure}

\paragraph{Decode step.} Requests have 1,024 input and 2,048 output tokens at the low rates and 4,096 input tokens
at \zoHiRateGPU and \zoAgxRateGPU~(\appref{app:eval}). With decode saturated and \zoDemoteRateGPU demoted per decode GPU, the step with \sys stayed within \zoStepMax of the native step on the
same nodes, where two native runs differed by up to \zoNativeNoise. At
\zoHiRateGPU and \zoAgxRateGPU, the step changed by \zoPairAdd, under 1\,\%~(\figref{fig:overhead}a).

\paragraph{Read time.} We measured the read demand of every prefill batch of the one-hour run at \sessSixteen sessions,
\rdBatches batches per stage. A batch's demand is its cached tokens times the stage's KV bytes per token, divided by the
stage's time for the batch, with every cached token counted as a NIC read. Per prefill GPU, the demand had a median of
\rdDemandPfifty, a P90 of \rdDemandPninety and a P99 of \rdDemandPnn, against \hwNIC per NIC rail. Per layer, the read
over one NIC rail took \rdRatioPnn of the layer's compute time at P99, so the reads stayed ahead of the forward
pass~(\secref{sec:design-read}). The pass waited \rdWaitFirst per request for reads in the first stage and \rdWaitRest
in the other stages, \rdWaitShare of stage time. Read-ahead cut the first
stage's wait to \rdWaitAhead per request in the run at \sessBest sessions.

\paragraph{Time to first token.} A whole-prompt hit read back from any tier of the pool reached its first token
within \zoTtftAll of a hit in the prefill GPUs' own cache, whose TTFT drifted by up to \zoTtftDrift. In these runs the
forward pass waited \zoReadWait per request in each stage for reads. The read-back hit
was \zoTtftVsRecompute earlier than recomputing the prompt~(\figref{fig:overhead}b,\,c).
\appref{app:eval} also gives the same reads under load and the cost of individual mechanisms of the pool~(\tabref{tab:overhead}).

On TensorRT-LLM, the directory spent \isCPU of CPU per request in the benchmark-tuned run at 756 sessions, \isCore of
one core for 32 GPUs over one hour. Replaying that stream for one, two, four and eight systems, with both requests
and pool size scaled, saturates one core at about
\dirSatReq requests per second, \dirSatSys systems of this workload~(\appref{app:ctl}).

\subsection{Correctness}
\label{sec:eval-correct}

A checking plug-in on earlier GB300 builds at lighter load compared each page byte for byte with the bytes written
and found no difference in \pagesFromGPU pages read from decode GPUs and \pagesFromHost pages read from host
arenas.
In the one-hour runs with sampled checksums on TensorRT-LLM, every read compares a sample of the full-attention
blocks and every window snapshot with a digest recorded when the bytes were written. A landing that fails the check
is discarded and its prompt recomputed.
Under the AgentX load at 128 sessions on GB300, a build that reads the pages of requests still
decoding compared every page a prefill stage read back with a checksum taken when the page was computed, and all \ckLoadPages pages per stage matched~(\appref{app:eval}).

The SGLang runs of \tabref{tab:e2e} ended without request errors, lost-page reports, expired leases or failed moves, and
the directory's invariant check passed after each window. Randomized testing of the core over \fuzzSeeds schedules found no
wrong read.

On GSM8K, a build of \sys that recomputes most of a shared prefix answered \gsmMainPct of the questions correctly,
and a build that reads the prefix from requests still decoding \gsmFixPct. Matched question by question, neither
build is ahead (sign test, $p=0.83$,~\appref{app:eval}). Both builds ran GLM-5.2 on the first 400 test questions
with a five-shot prefix at temperature 0.

\section{Related Work}
\label{sec:related}

\paragraph{Disaggregation and KV transfer.} DistServe~\cite{distserve}, Splitwise~\cite{splitwise} and
TetriInfer~\cite{tetriinfer} separate prefill from decode and hand off each request's KV, and
Mooncake~\cite{mooncake} schedules a disaggregated deployment by where KV resides. After the request, several systems keep
the decode copy on one decode instance, which later turns reach when routed back. MemServe~\cite{memserve} and
SGLang~\cite{hicache-pd} can index the decode copy, so a turn routed back to that instance receives only
the new suffix. PPD~\cite{ppd} can compute that suffix on the decode GPU that holds the history, and
AMPD~\cite{ampd} binds a request's rounds to one decode worker, from which prefill can read the history. MemServe
and SGLang also keep the prefill copy. \sys makes the copy that decode received the only main copy, and any prefill GPU reads this copy one-sided, so a hit does not depend on where the turn is routed.

\paragraph{KV stores and caching layers.} Within one instance, PagedAttention~\cite{vllm} manages KV in fixed-size
blocks and RadixAttention~\cite{sglang} reuses prefixes through a radix tree. CachedAttention~\cite{cachedattention}
keeps multi-turn KV in host memory and on disk and overlaps loading with compute layer by layer, Pensieve~\cite{pensieve} in GPU and host memory, and
Strata~\cite{strata} speeds up loading from a memory hierarchy. \tabref{tab:sharing} compares engine tiers backed by
the Mooncake store~\cite{mooncake,hicache} and decode-side retention with \sys. LMCache~\cite{lmcache} supplies local,
remote and peer backends. The Mooncake store and LMCache
write the engine's KV into a persistent store copy, whereas \sys retains the hand-off copy.

\paragraph{Pooled memory across prefill and decode.} Infinite-LLM~\cite{infinitellm} pools HBM across instances
for the in-flight KV of long requests, and TokenLake~\cite{tokenlake} for one deduplicated prefix cache, both
without host memory. In addition to prefill's own cache, Basin~\cite{basin} lends a capped share of decode memory to the
prompt KV that the hand-off delivered, which prefill requests back and decode reclaims.
CloudMatrix384~\cite{cloudmatrix} pools the host DRAM of a supernode, and Beluga~\cite{beluga} and
TraCT~\cite{tract} pool CXL memory, all without HBM. In a public write-up of an AgentX submission, registering the HBM of
prefill and decode GPUs in the Mooncake store as shared segments raised the hit rate together with other
changes~\cite{hbmpool-blog}.

\paragraph{Concurrent work.} Four concurrent preprints also address KV capacity. UnifiedSparse~\cite{unifiedkv} pairs prefill and decode GPUs in one NVLink domain and keeps a
running request's cold sparse-attention pages in the paired prefill GPUs' HBM. XPool~\cite{xpool} treats one node's
HBM and host memory as one pool in which each entry resides in one tier, so their capacities add. BraidKV~\cite{braidkv}
splits an agentic request's KV across memory tiers by how fast each part must load, and MFlashKV~\cite{mflashkv}
co-designs a sparse-attention model with a storage hierarchy. \sys differs in what the single copy is and where it
resides. Ownership follows the hand-off, so the copy decode received is the main copy of a session's prefix across
turns, and one directory places it in the HBM and host memory of both phases of a system. The closest design, Basin~\cite{basin}, also lets prefill request back prompt KV that the hand-off left in decode memory,
but keeps prefill's own cache beside that KV and caps decode's share. \sys makes decode's copy the only main copy and
manages it with host memory and spare prefill HBM under one directory, so a running request's KV counts once and
decode HBM adds distinct capacity.

\paragraph{Eviction and caching policy.} Storage caches faced the same duplication: \citet{demote} make client and
array caches exclusive with a DEMOTE operation, and cooperative caching~\cite{coopcache} and GMS~\cite{gms} manage
a cluster's memory as one cache. \sys is an exclusive hierarchy whose fill moves no extra bytes, because the hand-off already delivers the copy that
DEMOTE would have to move. Among the eviction policies a deployment chooses from, \sys's value order combines cost-aware caching as in GreedyDual-Size~\cite{gds} with reuse probabilities estimated
from observed ages as in LHD~\cite{lhd}. For KV, a production study ranks blocks by their workload's reuse
probability~\cite{kvwild}, LPC~\cite{lpc} predicts which conversations continue, and KVLearn~\cite{kvlearn} weighs
a hit's expected net saving against storage cost. InferCept~\cite{infercept} and Continuum~\cite{continuum} decide
whether to keep KV during a tool call. KVFlow~\cite{kvflow} and CacheScout~\cite{cachescout} predict reuse from
agent structure, and CacheWise~\cite{cachewise} from tool calls. \sys extends the scope of these policies to one
order over every block in every tier, with demotion before eviction.

\paragraph{Engine integration.} vLLM's KV connector~\cite{vllm-connector}, TensorRT-LLM's KV cache
connector~\cite{trtllm} and SGLang's HiCache storage backends~\cite{hicache} let an outside manager load and save
KV. \sys's contract is of the same kind as these connectors and adds the two operations its invariant needs:
decode claims the pages it received as the main copy, and the pool offers each rank the units that rank may drop on
its own. Scheduling and routing~\cite{orca,sarathiserve,llumnix,preble} are complementary to \sys, which leaves batching to the engine. Because a hit does not depend on placement, a router can
balance load alone.

\section{Conclusion}
\label{sec:conclusion}

In agentic sessions, almost every prompt token is history, and prefill recomputes the history that the cache has lost,
so the hit rate bounds the throughput of disaggregated serving. The goal of a KV cache is therefore the oracle bound,
the roofline hit rate of the system's KV capacity run as one cache, reached with zero overhead, together with the
throughput that prefill allows at that hit rate. \sys keeps more distinct KV in the memory of a system than a per-server cache or a shared store
by making the copy that the hand-off already delivers to decode the one main copy of each block. One directory places,
demotes and evicts the main copies across the HBM and host memory of both phases. Engines call the pool only through
hooks that enqueue, and reads are one-sided. On GB300 NVL72, the maximum throughput of TensorRT-LLM with \sys was
\trtOverMc that of TensorRT-LLM without \sys. On Vera Rubin NVL72, the maximum throughput of SGLang with \sys was
\sglOverNat that of SGLang without \sys. This throughput reached \mcSGLratio of the prefill bound at that run's hit rate. The same argument applies wherever a system already pays to move data between memories that could cache the
data, because that move can serve as the cache's write.

\bibliographystyle{atriumreport}
\bibliography{refs}

\begin{thebibliography}{55}
\providecommand{\natexlab}[1]{#1}
\providecommand{\url}[1]{\texttt{#1}}
\expandafter\ifx\csname urlstyle\endcsname\relax
  \providecommand{\doi}[1]{doi: #1}\else
  \providecommand{\doi}{doi: \begingroup \urlstyle{rm}\Url}\fi

\bibitem[Abhyankar et~al.(2024)Abhyankar, He, Srivatsa, Zhang, and
  Zhang]{infercept}
Abhyankar, R., He, Z., Srivatsa, V., Zhang, H., and Zhang, Y.
\newblock {InferCept}: Efficient intercept support for augmented large language
  model inference.
\newblock In \emph{Proceedings of the 41st International Conference on Machine
  Learning (ICML 2024)}, volume 235 of \emph{Proceedings of Machine Learning
  Research}, pp.\  81--95. PMLR, 2024.
\newblock URL \url{https://proceedings.mlr.press/v235/abhyankar24a.html}.

\bibitem[Agrawal et~al.(2024)Agrawal, Kedia, Panwar, Mohan, Kwatra, Gulavani,
  Tumanov, and Ramjee]{sarathiserve}
Agrawal, A., Kedia, N., Panwar, A., Mohan, J., Kwatra, N., Gulavani, B.,
  Tumanov, A., and Ramjee, R.
\newblock Taming {Throughput-Latency} tradeoff in {LLM} inference with
  {Sarathi-Serve}.
\newblock In \emph{18th USENIX Symposium on Operating Systems Design and
  Implementation (OSDI 24)}, pp.\  117--134, Santa Clara, CA, July 2024. USENIX
  Association.
\newblock ISBN 978-1-939133-40-3.
\newblock URL
  \url{https://www.usenix.org/conference/osdi24/presentation/agrawal}.

\bibitem[Aubrey(2026)]{nv-rubin-blog}
Aubrey, K.
\newblock Inside the {NVIDIA Vera Rubin} platform: Six new chips, one {AI}
  supercomputer.
\newblock
  \url{https://developer.nvidia.com/blog/inside-the-nvidia-rubin-platform-six-new-chips-one-ai-supercomputer/},
  2026.
\newblock NVIDIA Technical Blog.

\bibitem[Aubrey \& Stam(2025)Aubrey and Stam]{nv-bwu-blog}
Aubrey, K. and Stam, N.
\newblock Inside {NVIDIA Blackwell Ultra}: The chip powering the {AI} factory
  era.
\newblock
  \url{https://developer.nvidia.com/blog/inside-nvidia-blackwell-ultra-the-chip-powering-the-ai-factory-era/},
  2025.
\newblock NVIDIA Technical Blog.

\bibitem[Beckmann \& Sanchez(2015)Beckmann and Sanchez]{talus}
Beckmann, N. and Sanchez, D.
\newblock Talus: A simple way to remove cliffs in cache performance.
\newblock In \emph{2015 IEEE 21st International Symposium on High Performance
  Computer Architecture (HPCA)}, pp.\  64--75, 2015.
\newblock \doi{10.1109/HPCA.2015.7056022}.

\bibitem[Beckmann et~al.(2018)Beckmann, Chen, and Cidon]{lhd}
Beckmann, N., Chen, H., and Cidon, A.
\newblock {LHD}: Improving cache hit rate by maximizing hit density.
\newblock In \emph{15th USENIX Symposium on Networked Systems Design and
  Implementation (NSDI 18)}, pp.\  389--403, Renton, WA, April 2018. USENIX
  Association.
\newblock ISBN 978-1-939133-01-4.
\newblock URL
  \url{https://www.usenix.org/conference/nsdi18/presentation/beckmann}.

\bibitem[Cao \& Irani(1997)Cao and Irani]{gds}
Cao, P. and Irani, S.
\newblock Cost-aware {WWW} proxy caching algorithms.
\newblock In \emph{USENIX Symposium on Internet Technologies and Systems (USITS
  '97)}, pp.\  193--206. USENIX Association, 1997.
\newblock URL
  \url{https://www.usenix.org/legacy/publications/library/proceedings/usits97/cao.html}.

\bibitem[Dahlin et~al.(1994)Dahlin, Wang, Anderson, and Patterson]{coopcache}
Dahlin, M.~D., Wang, R.~Y., Anderson, T.~E., and Patterson, D.~A.
\newblock Cooperative caching: Using remote client memory to improve file
  system performance.
\newblock In \emph{Proceedings of the First USENIX Symposium on Operating
  Systems Design and Implementation (OSDI '94)}, pp.\  267--280. USENIX
  Association, 1994.
\newblock URL
  \url{https://www.usenix.org/legacy/publications/library/proceedings/osdi/dahlin.html}.

\bibitem[{DeepSeek-AI}(2024)]{deepseekv2}
{DeepSeek-AI}.
\newblock {DeepSeek-V2}: A strong, economical, and efficient mixture-of-experts
  language model, 2024.

\bibitem[Feeley et~al.(1995)Feeley, Morgan, Pighin, Karlin, Levy, and
  Thekkath]{gms}
Feeley, M.~J., Morgan, W.~E., Pighin, F.~H., Karlin, A.~R., Levy, H.~M., and
  Thekkath, C.~A.
\newblock Implementing global memory management in a workstation cluster.
\newblock In \emph{Proceedings of the Fifteenth ACM Symposium on Operating
  Systems Principles (SOSP '95)}, pp.\  201--212. ACM, 1995.
\newblock \doi{10.1145/224056.224072}.

\bibitem[Gao et~al.(2024)Gao, He, Sharma, Kang, Jevdjic, Deng, Yang, Yu, and
  Zuo]{cachedattention}
Gao, B., He, Z., Sharma, P., Kang, Q., Jevdjic, D., Deng, J., Yang, X., Yu, Z.,
  and Zuo, P.
\newblock {Cost-Efficient} large language model serving for multi-turn
  conversations with {CachedAttention}.
\newblock In \emph{2024 USENIX Annual Technical Conference (USENIX ATC 24)},
  pp.\  111--126, Santa Clara, CA, July 2024. USENIX Association.
\newblock ISBN 978-1-939133-41-0.
\newblock URL
  \url{https://www.usenix.org/conference/atc24/presentation/gao-bin-cost}.

\bibitem[He et~al.(2026)He, Jiang, Zhao, Xu, Yoneki, Cui, and Fu]{ampd}
He, W., Jiang, Y., Zhao, P., Xu, Q., Yoneki, E., Cui, B., and Fu, F.
\newblock Efficient multi-round {LLM} inference over disaggregated serving.
\newblock In \emph{Proceedings of the 43rd International Conference on Machine
  Learning (ICML 2026)}, volume 306 of \emph{Proceedings of Machine Learning
  Research}, pp.\  41479--41493. PMLR, 2026.
\newblock URL \url{https://proceedings.mlr.press/v306/he26r.html}.

\bibitem[Hu et~al.(2024{\natexlab{a}})Hu, Huang, Hu, Xu, Chen, Xie, Wang, Wang,
  Bao, Sun, and Shan]{memserve}
Hu, C., Huang, H., Hu, J., Xu, J., Chen, X., Xie, T., Wang, C., Wang, S., Bao,
  Y., Sun, N., and Shan, Y.
\newblock {MemServe}: Context caching for disaggregated {LLM} serving with
  elastic memory pool, 2024{\natexlab{a}}.
\newblock arXiv preprint.

\bibitem[Hu et~al.(2024{\natexlab{b}})Hu, Huang, Xu, Chen, Xu, Chen, Feng,
  Wang, Wang, Bao, Sun, and Shan]{tetriinfer}
Hu, C., Huang, H., Xu, L., Chen, X., Xu, J., Chen, S., Feng, H., Wang, C.,
  Wang, S., Bao, Y., Sun, N., and Shan, Y.
\newblock Inference without interference: Disaggregate {LLM} inference for
  mixed downstream workloads, 2024{\natexlab{b}}.
\newblock arXiv preprint.

\bibitem[Huang et~al.(2026)Huang, Zhang, Cai, Yang, Bao, Shi, Xie, Wang, Huang,
  Huang, and Dhanani]{hicache-pd}
Huang, Z., Zhang, S., Cai, S., Yang, Y., Bao, K., Shi, C., Xie, Z., Wang, S.,
  Huang, T., Huang, Z., and Dhanani, I.
\newblock {HiCache} across multi-parallelism and distributed serving.
\newblock LMSYS Org blog,
  \url{https://www.lmsys.org/blog/2026-11-02-hicache-distributed-serving/},
  2026.
\newblock November 2, 2026.

\bibitem[Jiang et~al.(2026)Jiang, Yang, Hu, Liu, Liu, and Zhu]{xpool}
Jiang, D., Yang, Y., Hu, Y., Liu, W., Liu, K., and Zhu, J.
\newblock {XPool}: A zero-redundancy, near-zero-overhead multi-tier {KV} pool
  for sparse-attention {LLM} serving.
\newblock arXiv:2612.05921, 2026.

\bibitem[{Kimi Team}(2025)]{kimilinear}
{Kimi Team}.
\newblock {Kimi Linear}: An expressive, efficient attention architecture, 2025.

\bibitem[Kwon et~al.(2023)Kwon, Li, Zhuang, Sheng, Zheng, Yu, Gonzalez, Zhang,
  and Stoica]{vllm}
Kwon, W., Li, Z., Zhuang, S., Sheng, Y., Zheng, L., Yu, C.~H., Gonzalez, J.,
  Zhang, H., and Stoica, I.
\newblock Efficient memory management for large language model serving with
  {PagedAttention}.
\newblock In \emph{Proceedings of the 29th Symposium on Operating Systems
  Principles (SOSP '23)}, pp.\  611--626. ACM, 2023.
\newblock \doi{10.1145/3600006.3613165}.

\bibitem[Li et~al.(2025)Li, He, Mang, Zhang, Mao, Chen, Zhou, Zhang, Cheung,
  Gonzalez, and Stoica]{continuum}
Li, H., He, R., Mang, Q., Zhang, Q., Mao, H., Chen, X., Zhou, H., Zhang, H.,
  Cheung, A., Gonzalez, J., and Stoica, I.
\newblock Continuum: Efficient and robust multi-turn {LLM} agent scheduling
  with {KV} cache time-to-live.
\newblock arXiv:2511.02230, 2025.

\bibitem[Li et~al.(2026{\natexlab{a}})Li, Lou, Lin, Wang, Zhang, Xu, and
  Chen]{braidkv}
Li, Q., Lou, C., Lin, W., Wang, H., Zhang, Y., Xu, K., and Chen, K.
\newblock {BraidKV}: Bandwidth-demand-aware {KV} cache placement for agentic
  {LLM} serving.
\newblock arXiv:2612.16196, 2026{\natexlab{a}}.

\bibitem[Li et~al.(2026{\natexlab{b}})Li, Liu, Xu, Zhang, Rabbani, and
  Zhang]{ppd}
Li, Z., Liu, J., Xu, Z., Zhang, Y., Rabbani, T., and Zhang, C.
\newblock Not all prefills are equal: {PPD} disaggregation for multi-turn {LLM}
  serving.
\newblock In \emph{Proceedings of the 43rd International Conference on Machine
  Learning (ICML 2026)}, volume 306 of \emph{Proceedings of Machine Learning
  Research}, pp.\  68755--68771. PMLR, 2026{\natexlab{b}}.
\newblock URL \url{https://proceedings.mlr.press/v306/li26dq.html}.

\bibitem[Lin et~al.(2024)Lin, Zhang, Peng, Zhao, Xiao, Sun, Liu, Zhang, Li,
  Qiu, Li, Ji, Xie, Li, and Lin]{infinitellm}
Lin, B., Zhang, C., Peng, T., Zhao, H., Xiao, W., Sun, M., Liu, A., Zhang, Z.,
  Li, L., Qiu, X., et~al.
\newblock {Infinite-LLM}: Efficient {LLM} service for long context with
  {DistAttention} and distributed {KVCache}.
\newblock arXiv:2401.02669, 2024.

\bibitem[Liu et~al.(2026)Liu, Yu, Jiang, Wang, and Wu]{kvlearn}
Liu, D., Yu, Y., Jiang, E., Wang, S., and Wu, Y.~N.
\newblock To keep or not to keep: Learning {KV} cache retention in
  disaggregated {LLM} serving systems.
\newblock In \emph{Proceedings of the 19th ACM International Systems and
  Storage Conference (SYSTOR '26)}, pp.\  52--65. ACM, 2026.
\newblock \doi{10.1145/3793230.3837769}.

\bibitem[Liu(2026)]{hbmpool-blog}
Liu, J.
\newblock {MiniMax M3.1 Flash} in {vLLM}: How {HBM} {KV} pooling helped deliver
  2.14$\times$ throughput.
\newblock \url{https://juntian777.github.io/optimize-vllm/m31f-hbm-pool/},
  2026.
\newblock Accessed 2026-12-13.

\bibitem[Liu et~al.(2025)Liu, Cheng, Yao, An, Chen, Feng, Huang, Shen, Zhang,
  Du, and Jiang]{lmcache}
Liu, Y., Cheng, Y., Yao, J., An, Y., Chen, X., Feng, S., Huang, Y., Shen, S.,
  Zhang, R., Du, K., and Jiang, J.
\newblock {LMCache}: An efficient {KV} cache layer for enterprise-scale {LLM}
  inference, 2025.
\newblock arXiv preprint.

\bibitem[Lu et~al.(2026)Lu, Zhou, Lin, and Ustiugov]{basin}
Lu, C., Zhou, B., Lin, Y., and Ustiugov, D.
\newblock When cache pressure becomes a trap: Metastability in agent serving.
\newblock arXiv:2611.02543, 2026.

\bibitem[Mi et~al.(2026)Mi, Hong, Lin, Yang, You, Wang, Xiong, Liu, Hu, Wang,
  and Guo]{unifiedkv}
Mi, J., Hong, Z., Lin, J., Yang, Y., You, J., Wang, H., Xiong, Y., Liu, Q., Hu,
  Y., Wang, B., and Guo, S.
\newblock {UnifiedSparse}: Cross-phase {KV} pooling for disaggregated sparse
  {LLM} serving.
\newblock arXiv:2612.15197, 2026.

\bibitem[{NVIDIA}(2023)]{trtllm}
{NVIDIA}.
\newblock {TensorRT-LLM}.
\newblock \url{https://github.com/NVIDIA/TensorRT-LLM}, 2023.
\newblock Software repository.

\bibitem[{NVIDIA}(2025{\natexlab{a}})]{nixl}
{NVIDIA}.
\newblock {NIXL}: {NVIDIA} inference xfer library.
\newblock \url{https://pypi.org/project/nixl/}, 2025{\natexlab{a}}.
\newblock Software package.

\bibitem[{NVIDIA}(2025{\natexlab{b}})]{nv-gb300-nvl72}
{NVIDIA}.
\newblock {NVIDIA GB300 NVL72}.
\newblock \url{https://www.nvidia.com/en-us/data-center/gb300-nvl72/},
  2025{\natexlab{b}}.
\newblock Product page.

\bibitem[{NVIDIA}(2026)]{nv-vr-nvl72}
{NVIDIA}.
\newblock {NVIDIA Vera Rubin NVL72}.
\newblock \url{https://www.nvidia.com/en-us/data-center/vera-rubin-nvl72/},
  2026.
\newblock Product page.

\bibitem[Pan et~al.(2025)Pan, Patel, Shen, Hu, Guan, Li, Qin, Wang, and
  Ding]{kvflow}
Pan, Z., Patel, A., Shen, Y., Hu, Z., Guan, Y., Li, W.-L., Qin, L., Wang, Y.,
  and Ding, Y.
\newblock {KVFlow}: Efficient prefix caching for accelerating {LLM}-based
  multi-agent workflows.
\newblock In \emph{Advances in Neural Information Processing Systems 38
  (NeurIPS 2025)}. Curran Associates, Inc., 2025.
\newblock \doi{10.52202/085713-4208}.

\bibitem[Patel et~al.(2024)Patel, Choukse, Zhang, Shah, Goiri, Maleki, and
  Bianchini]{splitwise}
Patel, P., Choukse, E., Zhang, C., Shah, A., Goiri, {\'I}., Maleki, S., and
  Bianchini, R.
\newblock Splitwise: Efficient generative {LLM} inference using phase
  splitting.
\newblock In \emph{2024 ACM/IEEE 51st Annual International Symposium on
  Computer Architecture (ISCA)}, pp.\  118--132. IEEE, 2024.
\newblock \doi{10.1109/ISCA59077.2024.00019}.

\bibitem[Qin et~al.(2025)Qin, Li, He, Cui, Ren, Zhang, Wu, Zheng, and
  Xu]{mooncake}
Qin, R., Li, Z., He, W., Cui, J., Ren, F., Zhang, M., Wu, Y., Zheng, W., and
  Xu, X.
\newblock Mooncake: Trading more storage for less computation {\textemdash} a
  {KVCache-centric} architecture for serving {LLM} chatbot.
\newblock In \emph{23rd USENIX Conference on File and Storage Technologies
  (FAST 25)}, pp.\  155--170, Santa Clara, CA, February 2025. USENIX
  Association.
\newblock ISBN 978-1-939133-45-8.
\newblock URL \url{https://www.usenix.org/conference/fast25/presentation/qin}.

\bibitem[{SemiAnalysis}(2026)]{agentx}
{SemiAnalysis}.
\newblock {AgentX} methodology and datasets.
\newblock \url{https://inferencex.semianalysis.com/infx/agentx}, 2026.
\newblock Part of InferenceX,
  \url{https://github.com/SemiAnalysisAI/InferenceX}; results dashboard:
  \url{https://inferencex.semianalysis.com/infx/inference}.

\bibitem[{SGLang Team}(2026)]{hicache}
{SGLang Team}.
\newblock {HiCache} system design and optimization.
\newblock \url{https://docs.sglang.io/docs/advanced_features/hicache_design},
  2026.
\newblock SGLang documentation; accessed 2026-12-10.

\bibitem[Shamis et~al.(2015)Shamis, Venkata, Lopez, Baker, Hernandez, Itigin,
  Dubman, Shainer, Graham, Liss, Shahar, Potluri, Rossetti, Becker, Poole,
  Lamb, Kumar, Stunkel, Bosilca, and Bouteiller]{ucx}
Shamis, P., Venkata, M.~G., Lopez, M.~G., Baker, M.~B., Hernandez, O., Itigin,
  Y., Dubman, M., Shainer, G., Graham, R.~L., Liss, L., et~al.
\newblock {UCX}: An open source framework for {HPC} network {APIs} and beyond.
\newblock In \emph{2015 IEEE 23rd Annual Symposium on High-Performance
  Interconnects (HOTI)}, pp.\  40--43, 2015.
\newblock \doi{10.1109/HOTI.2015.13}.

\bibitem[Srivatsa et~al.(2025)Srivatsa, He, Abhyankar, Li, and Zhang]{preble}
Srivatsa, V., He, Z., Abhyankar, R., Li, D., and Zhang, Y.
\newblock Preble: Efficient distributed prompt scheduling for {LLM} serving.
\newblock In \emph{The Thirteenth International Conference on Learning
  Representations (ICLR 2025)}, pp.\  37057--37082, 2025.
\newblock URL
  \url{https://proceedings.iclr.cc/paper_files/paper/2025/hash/5bc342f48de8264779952fac378f96dc-Abstract-Conference.html}.

\bibitem[Sun et~al.(2024)Sun, Huang, Zhao, Xiao, Zhang, Li, and Lin]{llumnix}
Sun, B., Huang, Z., Zhao, H., Xiao, W., Zhang, X., Li, Y., and Lin, W.
\newblock Llumnix: Dynamic scheduling for large language model serving.
\newblock In \emph{18th USENIX Symposium on Operating Systems Design and
  Implementation (OSDI 24)}, pp.\  173--191, Santa Clara, CA, July 2024. USENIX
  Association.
\newblock ISBN 978-1-939133-40-3.
\newblock URL
  \url{https://www.usenix.org/conference/osdi24/presentation/sun-biao}.

\bibitem[Tiwari et~al.(2026)Tiwari, Chugh, Rickert, Peter, Mahajan, and
  Shen]{cachewise}
Tiwari, S., Chugh, T., Rickert, N., Peter, S., Mahajan, R., and Shen, H.
\newblock {CacheWise}: Understanding workloads and optimizing {KVCache}
  management for efficiently serving {LLM} coding agents, 2026.
\newblock arXiv preprint.

\bibitem[{vLLM Team}(2026)]{vllm-connector}
{vLLM Team}.
\newblock {KVConnectorBase\_V1}: Base class for {KV} connectors, {API}
  reference.
\newblock
  \url{https://docs.vllm.ai/en/latest/api/vllm/distributed/kv_transfer/kv_connector/v1/base/},
  2026.
\newblock Accessed 2026-12-10.

\bibitem[Wang et~al.(2025)Wang, Han, Wei, Shen, Zhang, Fang, Chen, Yu, and
  Chen]{kvwild}
Wang, J., Han, J., Wei, X., Shen, S., Zhang, D., Fang, C., Chen, R., Yu, W.,
  and Chen, H.
\newblock {KVCache} cache in the wild: Characterizing and optimizing {KVCache}
  cache at a large cloud provider.
\newblock In \emph{2025 USENIX Annual Technical Conference (USENIX ATC 25)},
  pp.\  465--482, Boston, MA, July 2025. USENIX Association.
\newblock ISBN 978-1-939133-48-9.
\newblock URL
  \url{https://www.usenix.org/conference/atc25/presentation/wang-jiahao}.

\bibitem[Wong \& Wilkes(2002)Wong and Wilkes]{demote}
Wong, T.~M. and Wilkes, J.
\newblock My cache or yours? {Making} storage more exclusive.
\newblock In \emph{Proceedings of the 2002 USENIX Annual Technical Conference},
  pp.\  161--175. USENIX Association, 2002.
\newblock URL
  \url{https://www.usenix.org/legacy/publications/library/proceedings/usenix02/wong.html}.

\bibitem[Wu et~al.(2025)Wu, Zhang, Zhong, Huang, Zhu, Liu, and Jin]{tokenlake}
Wu, B., Zhang, Z., Zhong, Y., Huang, G., Zhu, Y., Liu, X., and Jin, X.
\newblock {TokenLake}: A unified segment-level prefix cache pool for
  fine-grained elastic long-context {LLM} serving.
\newblock arXiv:2508.17219, 2025.

\bibitem[Xie et~al.(2026)Xie, Xu, Zhao, An, Mailthody, Mahlke, Garland, and
  Kozyrakis]{strata}
Xie, Z., Xu, Z., Zhao, M., An, Y., Mailthody, V.~S., Mahlke, S., Garland, M.,
  and Kozyrakis, C.
\newblock Strata: Hierarchical context caching for long context language model
  serving.
\newblock In \emph{20th USENIX Symposium on Operating Systems Design and
  Implementation (OSDI 26)}, pp.\  1--16, Seattle, WA, July 2026. USENIX
  Association.
\newblock ISBN 978-1-939133-55-7.
\newblock URL
  \url{https://www.usenix.org/conference/osdi26/presentation/xie-zhiqiang}.

\bibitem[Xu et~al.(2026)Xu, Chen, Lai, Li, Guo, Xiong, Zhang, Zhuang, Zhang,
  Liang, Ruan, Wu, Li, Zhang, Zhu, Zhang, Liu, Huang, and Yan]{mflashkv}
Xu, W., Chen, W., Lai, X., Li, L., Guo, J., Xiong, S., Zhang, Y., Zhuang, J.,
  Zhang, J., Liang, S., et~al.
\newblock {MFlashKV}: {LLM} model and storage infrastructure co-design for
  high-performance sparse attention serving.
\newblock arXiv:2612.09588, 2026.

\bibitem[Yang et~al.(2025)Yang, Li, Li, and Lloyd]{lpc}
Yang, D., Li, A., Li, K., and Lloyd, W.
\newblock Learned prefix caching for efficient {LLM} inference.
\newblock In \emph{Advances in Neural Information Processing Systems 38
  (NeurIPS 2025)}. Curran Associates, Inc., 2025.
\newblock \doi{10.52202/085713-1526}.

\bibitem[Yang et~al.(2026)Yang, Hu, Li, Li, Zhu, Zhou, Lin, Dai, Kong, Zhang,
  Xu, and Liu]{beluga}
Yang, X., Hu, Q., Li, J., Li, F., Zhu, Y., Zhou, Y., Lin, Q., Dai, J., Kong,
  Y., Zhang, J., Xu, G., and Liu, Q.
\newblock Beluga: A {CXL}-based memory architecture for scalable and efficient
  {LLM} {KVCache} management.
\newblock \emph{Proceedings of the ACM on Management of Data}, 4\penalty0
  (1):\penalty0 1--29, 2026.
\newblock \doi{10.1145/3786627}.
\newblock SIGMOD '26.

\bibitem[Yoon et~al.(2025)Yoon, Min, Kim, Noh, and Kim]{tract}
Yoon, D., Min, Y., Kim, H., Noh, S.~H., and Kim, J.
\newblock {TraCT}: Disaggregated {LLM} serving with {CXL} shared memory {KV}
  cache at rack-scale.
\newblock arXiv:2512.18194, 2025.

\bibitem[Yu et~al.(2022)Yu, Jeong, Kim, Kim, and Chun]{orca}
Yu, G.-I., Jeong, J.~S., Kim, G.-W., Kim, S., and Chun, B.-G.
\newblock Orca: A distributed serving system for {Transformer-Based} generative
  models.
\newblock In \emph{16th USENIX Symposium on Operating Systems Design and
  Implementation (OSDI 22)}, pp.\  521--538, Carlsbad, CA, July 2022. USENIX
  Association.
\newblock ISBN 978-1-939133-28-1.
\newblock URL \url{https://www.usenix.org/conference/osdi22/presentation/yu}.

\bibitem[Yu et~al.(2025)Yu, Lin, and Li]{pensieve}
Yu, L., Lin, J., and Li, J.
\newblock Stateful large language model serving with {Pensieve}.
\newblock In \emph{Proceedings of the Twentieth European Conference on Computer
  Systems (EuroSys '25)}, pp.\  144--158. ACM, 2025.
\newblock \doi{10.1145/3689031.3696086}.

\bibitem[Zhang et~al.(2026)Zhang, Kim, Du, Liu, Feng, Zhong, Ching, Jiang, and
  Hu]{cachescout}
Zhang, R., Kim, C., Du, K., Liu, Y., Feng, S., Zhong, Y., Ching, C.-W., Jiang,
  J., and Hu, L.
\newblock Learning agent execution for {KV}-cache management in agentic
  serving, 2026.
\newblock arXiv preprint.

\bibitem[Zheng et~al.(2024)Zheng, Yin, Xie, Sun, Huang, Yu, Cao, Kozyrakis,
  Stoica, Gonzalez, Barrett, and Sheng]{sglang}
Zheng, L., Yin, L., Xie, Z., Sun, C., Huang, J., Yu, C.~H., Cao, S., Kozyrakis,
  C., Stoica, I., Gonzalez, J.~E., Barrett, C., and Sheng, Y.
\newblock {SGLang}: Efficient execution of structured language model programs.
\newblock In \emph{Advances in Neural Information Processing Systems 37
  (NeurIPS 2024)}, volume~37, pp.\  62557--62583. Curran Associates, Inc.,
  2024.
\newblock \doi{10.52202/079017-2000}.
\newblock URL
  \url{https://proceedings.neurips.cc/paper_files/paper/2024/hash/724be4472168f31ba1c9ac630f15dec8-Abstract-Conference.html}.

\bibitem[Zhong et~al.(2024)Zhong, Liu, Chen, Hu, Zhu, Liu, Jin, and
  Zhang]{distserve}
Zhong, Y., Liu, S., Chen, J., Hu, J., Zhu, Y., Liu, X., Jin, X., and Zhang, H.
\newblock {DistServe}: Disaggregating prefill and decoding for
  goodput-optimized large language model serving.
\newblock In \emph{18th USENIX Symposium on Operating Systems Design and
  Implementation (OSDI 24)}, pp.\  193--210, Santa Clara, CA, July 2024. USENIX
  Association.
\newblock ISBN 978-1-939133-40-3.
\newblock URL
  \url{https://www.usenix.org/conference/osdi24/presentation/zhong-yinmin}.

\bibitem[Zuo et~al.(2025)Zuo, Lin, Deng, Zou, Yang, Diao, Gao, Xu, Chen, Lu,
  Qiu, Li, Chang, Yu, Miao, Zheng, Li, Feng, Wang, Zong, Zhou, Zhou, Chen,
  Liao, Li, Zhang, Zhu, Wang, Xiao, Liang, Cao, Liu, Yang, Bai, Li, Xie, Wu,
  Yu, Chen, Liu, Ding, Zhu, Xia, Xiong, Yu, and Liao]{cloudmatrix}
Zuo, P., Lin, H., Deng, J., Zou, N., Yang, X., Diao, Y., Gao, W., Xu, K., Chen,
  Z., Lu, S., et~al.
\newblock Serving large language models on {Huawei} {CloudMatrix384}.
\newblock arXiv:2506.12708, 2025.

\end{thebibliography}
\appendix
\section{Implementation}
\label{app:status}

\paragraph{Adapters~(\secref{sec:impl}).} The SGLang adapter maps the six hook stages of \secref{sec:design-module}
onto 13 hook points of SGLang's plugin system. Stage 0 of a pipeline-parallel prefill server sends the prompt's keys at arrival, so the lookup overlaps the queue wait, and relays the plan to the other stages. Each stage loads its own layers through SGLang's layer-wise cache linker. On decode, the adapter protects a finished request's full pages
before SGLang releases the request, and drop orders run at the scheduler's safe point within a per-step budget. In the TensorRT-LLM adapter, a finished request's cache becomes a hold instead of being closed, and an engine that lacks pages calls the adapter back.

\paragraph{Directory.} One directory process per system wraps the core. Agents exchange msgpack messages with the
directory process over ZeroMQ.
\texttt{Directory.check()} verifies one main copy per block, prefix-closed residency and the byte accounting.
Randomized tests check every lookup against a brute-force reference while moves complete out of order.

\section{Design details}
\label{app:design}

\paragraph{Existing designs~(\secref{sec:overview}).} \tabref{tab:sharing} compares \sys with two designs that keep
KV beyond its request. SGLang's hierarchical cache~\cite{sglang,hicache} adds a host tier private to each instance and a
shared storage tier, such as the Mooncake store~\cite{mooncake}, with write-through or write-back between them.
Decode-side retention~\cite{memserve,hicache-pd} keeps the decode copy in the decode instance's memory after the turn, indexed per instance, so only that instance reuses it. The designs share building blocks: page-sized blocks keyed by a hash chain, host memory below the GPU, one-sided RDMA reads and the engine's own hand-off.

\begin{figure}[htp]
\centering
\includegraphics[width=\linewidth]{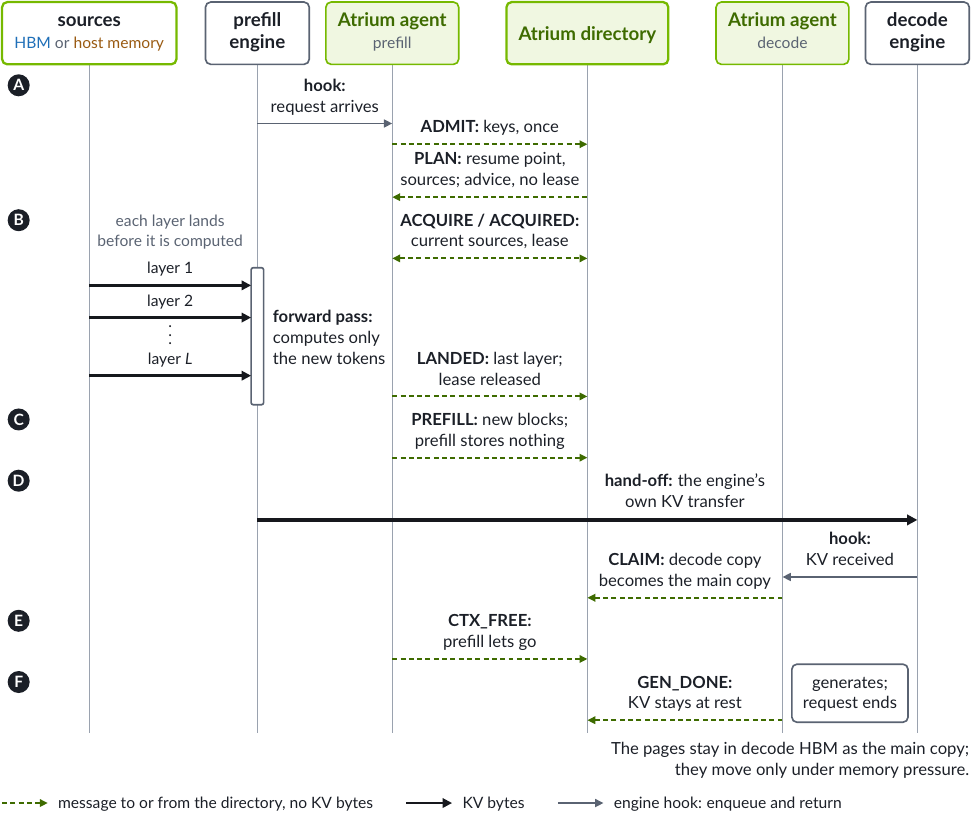}
\caption{One request between the sources of its prefix, the engines, their \sys agents and the directory. Seven messages to the directory, one plan and one grant back carry no KV bytes. The prefill side's mover reads each part from wherever it resides, layer by layer while the forward pass runs. The hand-off is the engine's own transfer. PREFILL is drawn before CLAIM; either order is accepted.}
\label{fig:request}
\end{figure}

\paragraph{One request, step by step~(\secref{sec:overview}).} \figref{fig:request} follows one turn. Until decode
claims the new blocks, they are the prefill engine's working pages.

\paragraph{Placement and eviction, in steps.} The directory's periodic tick runs the following loop over the locations
whose free memory, net of the pages their engines will allocate next, is below the low watermark
(\secref{sec:design-demote}--\secref{sec:design-evict}). The value $v$ ranks the units of the whole system in one order;
the loop takes them location by location.

\begin{center}
\begin{minipage}{0.93\linewidth}
\small
\begin{tabbing}
\quad\=\quad\=\quad\=\quad\=\kill
\textbf{for each} location $\ell$ below its low watermark, most urgent first:\\
\>\textbf{while} free$(\ell)$ $<$ high watermark$(\ell)$:\\
\>\>$u \leftarrow$ the unit at rest in $\ell$ with the lowest $v(u)=R(a_u)\,T_{\mathrm{pf}}(u)/B(u)$; skip busy copies\\
\>\>$T \leftarrow$ allowed targets of $\ell$ with free space $\ge B(u)$ \quad (decode HBM: own host, then prefill-node hosts)\\
\>\>\textbf{if} $T\neq\emptyset$: move $u$ to $\arg\min_{t\in T}$ pathcost$(\ell,t)$, in paced slices;\\
\>\>\>\>a target holding a secondary copy of $u$ takes it by relabeling (a flip)\\
\>\>\textbf{else if} $\ell$ is a host and spare prefill HBM has free or parked pages:\\
\>\>\>copy $u$ into the lowest-value of them, dropping the KV parked there;\\
\>\>\>the prefill copy is the main copy, the host copy a secondary copy\\
\>\>\textbf{else}: drop $u$; cut its chain at $u$, so residency stays prefix-closed\\
\textbf{for each} decode rank: offer its secondary copies, then idle main-copy tails, then the lowest-value units,\\
\>as pages the rank may drop at once if its engine needs them before a move completes
\end{tabbing}
\end{minipage}
\end{center}

\paragraph{Parallelism and layout~(\secref{sec:design-layout}).} An attention-data-parallel rank holds whole blocks of
its own requests and is one location. The members of a group that forms one location change their page tables only at
a lockstep point carried by the engine's per-iteration broadcast.

\paragraph{Attention mechanisms~(\secref{sec:design-attn}).} The four rules of \secref{sec:design-attn} apply to each
mechanism as follows.
\begin{itemize}
\item \emph{Grouped-query and multi-head attention.} Each member of a tensor-parallel instance holds a slice of the
heads of every block. A decode member that demotes a block writes its slices at their place in the whole block's host
slot, so host memory holds each block in one layout.
\item \emph{Multi-head latent attention.} The blocks of a latent-attention layer~\cite{deepseekv2} resume at any
resident block.
\item \emph{Resumable ends.} A resumable end is the state at a position plus the blocks that state needs right before
the position, moved and dropped together. Decode claims the resumable end at the prompt boundary, so the next turn
hits exactly up to that boundary. A resumable end that a later end of the same chain supersedes is evicted first.
\item \emph{Sliding-window attention.} A window layer needs the KV of the $W$ tokens before a position, so its state is
the window layer's pages of the $W+R$ tokens before the end. The rewind tail $R$ lets one end serve a resume up to $R$
tokens earlier. The engines' own caches also keep window state at prompt ends, but they evict window pages and
full-attention pages in separate orders and can hold full-attention blocks from which no request can resume.
\item \emph{Linear attention.} A layer such as Kimi Delta Attention~\cite{kimilinear} keeps a recurrent state instead
of KV per token, so its resumable end is the state at the end.
\item \emph{Branch points.} When a request's prefix leaves a stored chain at a block that no resumable end serves, the
request records one at that branch point during its prefill if the recomputation it saves per byte exceeds the value
per byte of recently evicted units.
\end{itemize}

\paragraph{Reads of a running request's pages~(\secref{sec:design-read}).} Each holder of pages has a counter, and the
grant carries the counter's value. The reader compares that value with one small read after the bytes land. A mismatch
voids only that read, whose request computes those blocks as a miss. Pinning the pages instead would return pages to the engine's retract loop late, so the engine could retract one more request.

\paragraph{Ownership and ordering~(\secref{sec:design-own}).} Every copy is in one of four states, each with one
owner that may change it~(\tabref{tab:own}). A copy that is pinned by a running request, leased to a reader or the source of a move is \emph{busy} and is never demoted or offered. A drop the directory orders for leased pages waits until the lease ends. An engine's own free does not wait, and the counter check voids the reads the free overlaps.
A lost process (deregistered, silent, or replaced) cuts every chain before its
first lost main block, so surviving prefixes stay resumable. After a directory restart, each rank returns the pages it
holds for the pool and rejoins with an empty view. Serving continues, and the pool refills from traffic.

\begin{table}[htp]
\centering
\small
\caption{States of a copy in the directory.}
\label{tab:own}
\setlength{\tabcolsep}{4pt}
\begin{tabular}{@{}>{\raggedright\arraybackslash}p{2.2cm}>{\raggedright\arraybackslash}p{4.4cm}
>{\raggedright\arraybackslash}p{4.4cm}>{\raggedright\arraybackslash}p{4.6cm}@{}}
\toprule
State & Held by & Changed by & Synchronized by \\
\midrule
Main & the location that holds the pages & the directory (move, flip, drop); the rank when its engine needs the pages & PREFILL, CLAIM, move completion, GEN\_DONE \\
\addlinespace
Secondary & free space of a location & the directory, or the rank when its engine needs the pages & drop report; a flip relabels it \\
\addlinespace
Leased & copies granted at ACQUIRE & nobody until LANDED, loss of the reader or the lease bound; an engine's own free voids the read & ACQUIRE, LANDED \\
\addlinespace
In flight & the source and target of a move & the mover; the directory settles it & move order, move completion \\
\bottomrule
\end{tabular}
\end{table}

\section{Evaluation details}
\label{app:eval}

\paragraph{The SGLang curves~(\figref{fig:pareto}, right).} Throughput is per GPU, and the points of a set use different
numbers of GPUs. The published best result is the seven points of the TensorRT-LLM submission of \pubRunDate on the
benchmark's dashboard~\cite{agentx}, on \pubGpusLo to \pubGpusHi GPUs. It shows the public state of the platform and is not a controlled comparison. SGLang without \sys is the non-dominated set of \glmBeforeN one-hour runs without \sys from the SGLang work's reproduction package for this platform, dated \sglFirstDate to \sglLastDate on \sglGpusLo to
\sglGpusHi GPUs. The two highest points of SGLang without \sys use seven and six prefill servers (\gpusSGL and
\gpusSGLSecond GPUs), against five in the runs with \sys. Above \xSGLDecodeDP tokens/s per user, SGLang without \sys
decodes with tensor parallelism. Our best joins the runs with \sys of \tabref{tab:e2e} with our non-dominated runs without \sys. We have no run between \xAtrThirteenHi and \xBestNoAtr tokens/s per user, so the curve over that interval is not a measurement. Above \xAtrThirteenHi, the curve's distance to SGLang without \sys is a difference between SGLang configurations, not an effect of \sys. Each curve is a monotone cubic curve through its runs that never passes above the higher of two neighboring runs, and no omitted run lies above its
set's curve.

\paragraph{The TensorRT-LLM curves~(\figref{fig:pareto}, left).} The published best result is the \museShownPub points of the
dashboard's SGLang and TensorRT-LLM submissions for this platform that no other published point exceeds on both axes, read on \musePubFetched. The runs with \sys and with the Mooncake store use the same container image. Each set of runs is the best measured for its system. The figure draws the
\museShownMc store runs not exceeded on both axes among \museMcPoints, and \museShownAtr runs with \sys:
\museShownAda with adaptive eviction and \museShownLru with recency eviction. Recency
runs not drawn are exceeded on both axes or lie within \museAtrLeftMax below the curve.

\begin{table}[h]
\centering
\small
\caption{One-hour runs of GLM-5.2 on Vera Rubin NVL72: the highest point of SGLang without \sys and its point on 36 GPUs, and
the runs with \sys on 36 GPUs (nine runs in seven rows), of which \figref{fig:pareto} draws three.}
\label{tab:e2e}
\begin{tabular}{@{}lrrrrr@{}}
\toprule
System & Sessions & Tok/s/GPU & P90 per-user tok/s & P90 TTFT & Runs \\
\midrule
SGLang without \sys (\gpusSGL GPUs) & \sessSGL & \ySGL & \xSGL & \ttftSGL & 1 \\
SGLang without \sys & \sessSGLSys & \ySGLSys & \xSGLSys & \ttftSGLSys & 1 \\
SGLang with \sys & 1,300 & \yAtrThirteen & \xAtrThirteenLo--\xAtrThirteenHi & \ttftAtrThirteen & 3 \\
SGLang with \sys & 1,400 & \yAtrFourteen & \xAtrFourteen & \ttftAtrFourteen & 1 \\
SGLang with \sys (second system) & 1,400 & \yAtrFourteenB & \xAtrFourteenB & \ttftAtrFourteenB & 1 \\
SGLang with \sys & 1,500 & \yAtrFifteen & \xAtrFifteen & \ttftAtrFifteen & 1 \\
SGLang with \sys (second system) & 1,550 & \yAtrFifteenFifty & \xAtrFifteenFifty & \ttftAtrFifteenFifty & 1 \\
SGLang with \sys & 1,600 & \ySixteen & \xSixteen & \ttftSixteen & 1 \\
SGLang with \sys & 1,700 & \yBest & \xBest & \ttftBestPninety & 1 \\
\bottomrule
\end{tabular}
\end{table}

\paragraph{Configuration of the SGLang runs with \sys.} Five prefill workers each run four pipeline stages on one node
(20 GPUs), and one decode instance runs attention data parallelism over sixteen GPUs on four nodes, with at most
\maxRunning running requests per rank. One 64-token page of KV is \pageBytes. Decode demotes in 8\,MiB slices capped
at \demoteCapEval per decode rank. Eviction is by recency with two age classes. In the \sessBest-session run, the
directory orders the ordinary class by the return density it measures for each chain's length and idle age, with no workload prior. In that run, one prefill instance computed \pNewRate new tokens per second in full batches. The points at
\sessFifteenFifty and \sessSixteen sessions kept a secondary copy of each computed prefix on its prefill worker. Any
prefill-side copy is worth \ceilNoPrefill of infinite-cache hit rate~(\secref{sec:bg-workload}).

\begin{figure}[h]
\centering
\includegraphics[width=0.62\linewidth]{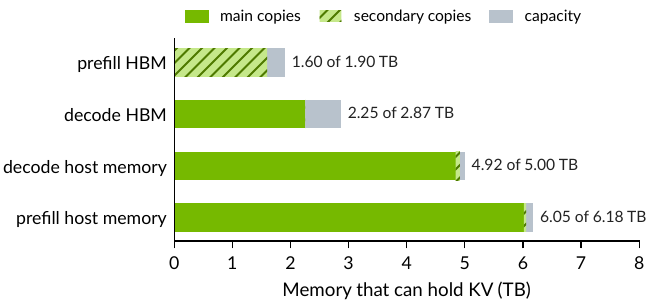}
\caption{Memory that can hold KV in each tier (grey) and the copies the directory held \capSnapDelay after the
\sessSixteen-session run, with no traffic in between. Main copies are green. Hatched secondary copies are the prefixes each prefill worker kept. Decode-node arenas are \sixDHostCap and prefill-node arenas
\sixPHostCap, against \capDHost and \capPHost in the \sessThirteen-session configuration of \secref{sec:eval-setup}.}
\label{fig:capacity}
\end{figure}

\paragraph{Costs of single mechanisms~(\tabref{tab:overhead}).} Each row isolates one mechanism, most under injected
traffic. The injection tests fix the decode load on two nodes and add reads or writes in randomized 60-second windows.
An unsliced demotion copy lengthened a synthetic decode step by \pacingUnslicedAbs, so demotion is paced. Paced at 2--5\,GB/s, a copy over the NIC into a prefill node's host memory, beside a decode step on the same GPU, left
the step at the test's noise floor on both platforms.

\begin{table}[htp]
\centering
\small
\caption{Cost of single mechanisms of the pool to the engine, from counters of serving runs and from microbenchmarks.
One run per row, on Vera Rubin unless noted. \figref{fig:overhead}a gives the cost of the whole pool to a saturated decode.}
\label{tab:overhead}
\begin{tabular}{@{}p{6.4cm}p{8.2cm}@{}}
\toprule
Measurement & Result \\
\midrule
Hooks on the decode scheduler thread, under load & \hookShare of the thread's time \\
One hook call (GB300) & \hookCallPrefill on a prefill stage, \hookCallDecode on a decode rank \\
ADMIT to PLAN round trip & median \planRTTpfifty, 99th percentile \planRTTpnn \\
Forward pass waiting for reads & \readWait per request, \readWaitShare of the first stage \\
Reading a decode GPU's HBM at up to 9\,GB/s & decode step median \injGPUmed, 99th percentile \injGPUpninety (within spread) \\
Reading a decode node's host at 0--80\,GB/s (GB300) & median step \injHostRead per 10\,GB/s; passes differ by \injHostReadSpread \\
Writing a decode node's host at 0--40\,GB/s (GB300) & median step \injHostWrite per 10\,GB/s, smaller than the \injHostWriteSpread between passes \\
Demotion copy on one GPU, synthetic decode step of \pacingStep & unsliced \pacingUnsliced; paced at 10\,GB/s \pacingTen; at 5\,GB/s \pacingFive, inside the noise floor of \pacingNoiseFloor \\
Parking KV in prefill HBM during prefill & forward pass \parkForward; pages back in \parkReclaim (median) \\
Moves in one hour & \movesHour, all succeeded \\
\bottomrule
\end{tabular}
\end{table}

\paragraph{The whole pool beside a saturated decode~(\secref{sec:eval-overhead}).} Prompts share no prefix, and enough
requests run that every GPU stays at its cap of running requests for most steps. The step time is the median over steps
at the cap, and arms are compared only on the same pair of nodes, because the same native configuration differs by up
to \zoPairSpread between pairs. In the low-rate arms \sys kept every finished request's KV. At \zoHiRateGPU and
\zoAgxRateGPU, the arms ran interleaved on freshly started servers, and the step was \zoRateAdd longer across the sets. These
runs fix the speculative acceptance length at 3.91 tokens and turn off \sys's diagnostic timing of the scheduler loop.
With the timing on, as in the measured build, the step was \zoTimingDelta longer.

\paragraph{Time to first token by tier~(\secref{sec:eval-overhead}).} On the GB300 nodes of \figref{fig:overhead}, with random weights and one
request at a time, we measured a whole-prompt hit from each tier~(\figref{fig:overhead}b). \sys cells are medians of 12 requests and native cells of 24. The prefill-HBM case uses an option, off by default, that lets prefill keep the prefix it computed. The host-memory cases use demotion watermarks tighter than the default, so that the prefix resides in host memory. The native arm ran first and
last, and its drift between the two runs, up to \zoTtftDrift, is the noise floor. Under a steady background load of
\zoLoadSessions sessions that share no prefix, the same read-backs differed from the native hit by amounts whose
bootstrap 95\,\% intervals contain 0, at a resolution of about 100\,ms.

\paragraph{Correctness checks~(\secref{sec:eval-correct}).} GSM8K ran on two GB300 nodes (NVFP4 weights, FP8 KV, four
prefill stages, four decode GPUs) with natural speculative acceptance. Over 144 pairs of passes, the build that reads
the pages of requests still decoding answered 40 questions correctly more often than the other build and 43 less often
(two-sided sign test, $p=0.83$). For the AgentX check of that build, each prefill stage records a 64-bit checksum of
every page it computes and compares every page it reads back. It keeps the 16 most recent distinct checksums per key,
because recomputing the same tokens does not always give the same bytes. In about 27 minutes at 128 sessions, all
\ckLoadPages pages per stage that were read back matched, and no read overlapped a retract.

\paragraph{Prefill HBM as the last tier~(\secref{sec:design-ctxpool}).} In a microbenchmark on one pipeline-parallel
prefill instance, KV entered the GPUs from the node's own host memory at \parkIngest. The forward pass stayed \parkForward{} of the pass without ingest. A trace replay of the \sessFifteen-session run through the real directory, service and arena allocator~(\tabref{tab:sim}) models capacity, placement and eviction but not scheduling or link contention, so it predicts hit rates only. Over the whole hour it predicted \simHit against \simHitHW measured. In this replay, an idealized placement that parks host-evicted KV in \parkSpare of spare prefill HBM is worth
about as much as the same amount of host memory.

\begin{table}[htp]
\centering
\small
\caption{What added capacity is worth in a trace replay of the directory (not hardware). Each row replays the
\sessFifteen-session one-hour run once; hit rates are per block over the window from 600 to 3,600\,s. The prefill HBM
row is idealized: coldest first across all prefill GPUs, with free reads.}
\label{tab:sim}
\begin{tabular}{@{}lrr@{}}
\toprule
Capacity added & Hit rate & Newly computed prefill tokens per request \\
\midrule
none (calibration) & \simHitSteady & \simNewBase \\
host memory, +0.73\,TB & +\simHostSmall & \simNewHostSmall \\
host memory, +1.2\,TB & +\simHostLarge & \simNewHostLarge \\
spare prefill HBM, \parkSpare & +\parkHit & \simNewPHBM{} (\parkTokens) \\
\bottomrule
\end{tabular}
\end{table}

\subsection{TensorRT-LLM runs with recency eviction}
\label{app:muse}

\paragraph{Configuration.} These runs evict by recency (strict LRU), superseded window snapshots first and then the least recently used unit, so no policy setting comes from the workload and the runs measure the structure of the pool. Between points, only the sessions, start-up limits and numbers and layouts of prefill and decode GPUs differ. Where decode runs
attention data parallelism over 16 GPUs, decode HBM and decode-node host memory are in the pool. A
run counts when it completes the hour with every request served.

\paragraph{Baselines.} The Mooncake store runs the benchmark submission's store configuration for this model: the
store's master evicts by lease and watermark, prefill servers write through the store's connector, and decode-node
host memory is lent to the store. For the store we tuned the numbers of prefill and decode GPUs, the sessions and a cap
on decode KV, the one setting the runs with \sys also set per point. The submission's two switches that keep window
state at branch points changed the store's throughput by \museAnchDiff; its prefill-priority switch, which needs an order the runs with \sys do not use, cost the store \museMcPrio, so the store runs without the switch. The engine's own cache
has a host tier on each prefill server and session-affinity routing. For \tabref{tab:muse-lru}, we interpolate each other line linearly between its frontier runs at the per-user
speed of each run with \sys, and we do not extrapolate.

\paragraph{Equal per-user speed and hit rate.} From \museEqMidLo to \museEqMidHi tokens/s per user, \sys served \museEqMid more
than the Mooncake store. Among runs with at most \hcapGib of KV capacity per session, \sys served \hcapAtrHit of prompt
tokens from cache, the Mooncake store \hcapMcHit and the engine's own cache \hcapNatHit.

\begin{table}[htp]
\centering
\footnotesize
\caption{The runs with \sys and recency eviction on TensorRT-LLM that no other such run exceeds on both axes: Muse
Spark on GB300 NVL72, one-hour runs, each with every request served. The last two columns read each other line at the run's per-user speed (``--'': outside that line's range).}
\label{tab:muse-lru}
\setlength{\tabcolsep}{4pt}
\begin{tabular}{@{}rrrrrrrr@{}}
\toprule
& & & & & & \multicolumn{2}{c}{\sys over, at equal per-user speed (\%)} \\
\cmidrule(lr){7-8}
GPUs & Sessions & Per-user & Tok/s/GPU & P90 & Hit & Mooncake & Published \\
(P\,+\,D) & & tok/s & & TTFT (s) & (\%) & store & best result \\
\midrule
16\,+\,16 & 700 & 94.7 & 109{,}926 & 5.00 & 95.24 & -- & +28.9 \\
16\,+\,16 & 650 & 98.9 & 106{,}648 & 3.46 & 95.69 & -- & +25.5 \\
12\,+\,16 & 550 & 108.1 & 104{,}019 & 4.13 & 95.81 & -- & +23.2 \\
20\,+\,32 & 790 & 155.4 & 86{,}043 & 5.83 & 95.44 & +11.0 & +7.6 \\
16\,+\,32 & 665 & 187.4 & 81{,}430 & 6.49 & 95.56 & +9.8 & +11.2 \\
16\,+\,32 & 630 & 218.3 & 77{,}530 & 7.25 & 95.81 & +6.0 & +16.5 \\
8\,+\,32 & 420 & 325.8 & 63{,}154 & 7.94 & 96.29 & +7.6 & +62.0 \\
8\,+\,32 & 400 & 331.8 & 62{,}649 & 6.32 & 96.39 & +9.8 & +66.7 \\
8\,+\,32 & 245 & 409.0 & 43{,}166 & 5.28 & 96.57 & +1.6 & +51.0 \\
4\,+\,24 & 60 & 611.8 & 17{,}154 & 6.15 & 97.14 & +0.8 & +26.6 \\
4\,+\,32 & 53 & 757.0 & 11{,}272 & 6.98 & 97.24 & +1.0 & +211.1 \\
4\,+\,48 & 40 & 850.0 & 5{,}910 & 5.76 & 97.41 & -- & -- \\
\bottomrule
\end{tabular}

\end{table}

\paragraph{Host memory and the knee.} At 16 prefill and 16 decode GPUs we capped every arena at 75 and 50\,\% of its
size in the \museLruSess-session run and ran each size at two loads chosen before the runs to bracket the knee
predicted from $D$ (Corollary~\ref{cor:cliff}, \tabref{tab:host-cap}). Each bracket contains that knee,
\hcPredSeventyFive and \hcPredFifty sessions. Counting host memory alone would predict \hcHostOnlySeventyFive and
\hcHostOnlyFifty, below runs that met the target at \hcPassSeventyFive and \hcPassFifty sessions.

\begin{table}[htp]
\centering
\footnotesize
\caption{Host memory and the knee at 16 prefill and 16 decode GPUs: Muse Spark on TensorRT-LLM, GB300 NVL72, recency eviction,
one-hour runs, each with every request served. Host memory is the share of each arena in the run at \museLruSess
sessions; $D$ counts prefill HBM, decode HBM and host memory; distinct KV per session is the directory's count,
averaged over the hour.}
\label{tab:host-cap}
\setlength{\tabcolsep}{4pt}
\begin{tabular}{@{}rrrrrrrrr@{}}
\toprule
Host & D & Sessions & Distinct KV & Tok/s/GPU & Per-user & P90 & Hit & Within \\
memory & (GiB) & & per session (GiB) & & tok/s & TTFT (s) & (\%) & 8\,s \\
\midrule
100\,\% & 9{,}949 & 650 & 11.95 & 106{,}648 & 98.9 & 3.46 & 95.69 & yes \\
100\,\% & 9{,}960 & 700 & 10.98 & 109{,}926 & 94.7 & 5.00 & 95.24 & yes \\
100\,\% & 9{,}920 & 730 & 10.35 & 107{,}367 & 93.2 & 8.30 & 94.72 & no \\
\addlinespace
75\,\% & 8{,}637 & 590 & 10.95 & 96{,}497 & 103.7 & 3.87 & 95.17 & yes \\
75\,\% & 8{,}637 & 670 & 9.22 & 88{,}099 & 104.2 & 19.92 & 93.05 & no \\
\addlinespace
50\,\% & 7{,}316 & 495 & 10.39 & 82{,}566 & 115.9 & 3.57 & 94.54 & yes \\
50\,\% & 7{,}316 & 575 & 8.51 & 77{,}400 & 113.7 & 14.26 & 92.09 & no \\
\bottomrule
\end{tabular}

\end{table}

\paragraph{Decode HBM as a tier.} With decode outside the pool and decode-node host memory pooled through host daemons,
the pooled capacity fell to \hoDRatio of its value, and the knee moved from \hcKneeFull sessions to between \hoKneeLo
and \hoKneeHi~(\tabref{tab:muse-handoff}).

\begin{table}[htp]
\centering
\footnotesize
\caption{The hand-off as the store at 16 prefill and 16 decode GPUs: Muse Spark on TensorRT-LLM, GB300 NVL72, recency eviction,
one-hour runs, each with every request served. Without the hand-off, decode is outside the pool and decode-node host
memory is pooled through host daemons. $D$ is the pooled capacity; distinct KV is the directory's count, averaged over
the hour.}
\label{tab:muse-handoff}
\setlength{\tabcolsep}{4pt}
\begin{tabular}{@{}lrrrrrrrrr@{}}
\toprule
Hand-off & Sessions & D & Distinct KV & in decode & Tok/s/GPU & Per-user & P90 & Hit & Within \\
is the store & & (GiB) & (GiB) & HBM (GiB) & & tok/s & TTFT (s) & (\%) & 8\,s \\
\midrule
yes & 700 & 9{,}960 & 7{,}684 & 1{,}948 & 109{,}926 & 94.7 & 5.00 & 95.24 & yes \\
\addlinespace
no & 440 & 6{,}718 & 5{,}874 & 0 & 77{,}033 & 123.3 & 2.25 & 95.75 & yes \\
no & 500 & 6{,}921 & 6{,}044 & 0 & 85{,}281 & 115.3 & 2.72 & 95.43 & yes \\
no & 590 & 6{,}671 & 5{,}289 & 0 & 65{,}578 & 113.7 & 36.67 & 90.66 & no \\
no & 640 & 6{,}927 & 5{,}450 & 0 & 54{,}924 & 112.7 & 57.19 & 88.66 & no \\
no & 700 & 6{,}738 & 5{,}245 & 0 & 28{,}816 & 121.1 & 225.24 & 78.23 & no \\
\bottomrule
\end{tabular}

\end{table}

\paragraph{Branch-point snapshots.} At 8 prefill and 32 decode GPUs, turning branch-point snapshots off lowered throughput
by \museForkOffA at 420 sessions and \museForkOffB at 400. The P90 TTFT rose from \museForkOnATTFT and \museForkOnBTTFT to
\museForkOffATTFT and \museForkOffBTTFT, and the hit rate fell from \museForkHitOn to \museForkHitOff.

\paragraph{Hit rate against the oracle and an infinite cache.} For each run of \tabref{tab:muse-lru} we replayed its
request stream through one cache of the run's KV capacity, the prefill HBM, decode HBM and host memory less the 99th
percentile of the KV in flight, under recency eviction and with a match resuming at every prompt end and branch
point~(\secref{sec:bound}). The runs reach \orcShareTrt of this oracle hit rate. At \museLruSess sessions the cache
holds \orcCapTrt and the oracle hit rate is \orcHitTrt. Through an infinite cache, which never evicts, the runs reach
\orcShare of its hit rate.

\paragraph{Prefill bound.} On all \oosRuns end-to-end runs of this engine, with \sys, the Mooncake
store and the engine's own cache, no run computed prompt tokens per prefill GPU faster than \oosMax times the rate
fitted in \appref{app:model}, and the \oosSatN runs with prefill busy at least 98\,\% of the time computed \oosSatRange times that rate.

\section{Controlled experiments}
\label{app:ctl}

\begin{figure}[t]
\centering
\includegraphics[width=\linewidth]{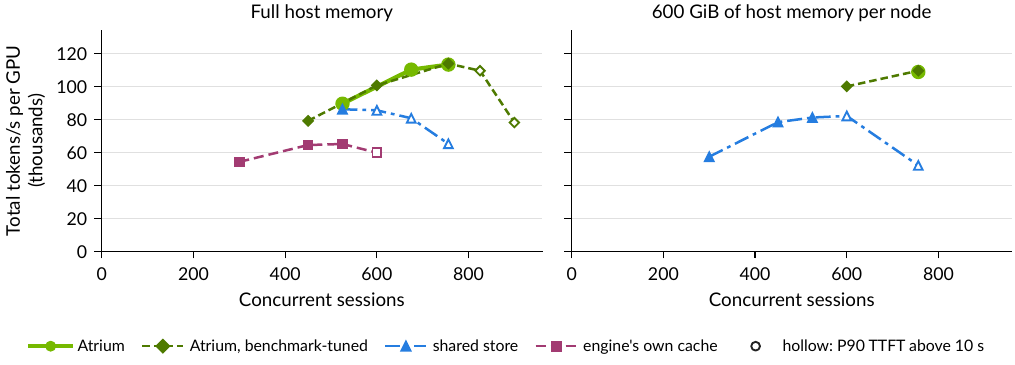}
\caption{\sys sustains \ctlSessAtr sessions within the 10\,s P90 TTFT target and delivers \ctlOverShm the shared store's
goodput and \ctlOverNat that of the engine's own cache.
Each point is the mean throughput of one-hour runs at that number of concurrent sessions, and a hollow marker
misses the target. All four arms serve Muse Spark on TensorRT-LLM on the same 32 GB300 GPUs, 16 for prefill and 16 for
decode, with the same host memory. The \emph{engine's own cache} keeps KV in each prefill server's HBM and host
memory, and the router sends each session to the same server. The \emph{shared store} is a KV store behind the
engines: the copy that prefill computes is the main copy, it moves to one host-memory pool shared by all nodes, and
any prefill server reads it back from there. \emph{\sys, benchmark-tuned} evicts with idle-age constants fitted to
this workload, and \sys estimates its dead age at run time~(\secref{sec:eval-setup}). Left: host memory sized by
\sys, \ctlHostAuto in all; right: 600\,GiB per node.
At 756 sessions on the right, the benchmark-tuned arm waits for free space as the other arms do.}
\label{fig:goodput}
\end{figure}

\paragraph{Testbed.} The controlled experiments run the TensorRT-LLM deployment of \secref{sec:eval-setup} in the
benchmark submission's layout, with the prefill instances on four nodes and the decode instance on the other four. Host
memory for KV is either sized automatically by \sys (\emph{full host memory}, \ctlHostAuto over the eight nodes) or
fixed at 600\,GiB per node (\ctlHostSix), the size at which memory is the bottleneck at 756 sessions. Every arm runs the
same container image, TensorRT-LLM commit, client and traces on a freshly started deployment. Each run warms up with ten
requests per session and is scored over the next hour. The speculative acceptance length is fixed, as the benchmark
requires. Every arm built on \sys's data plane uses the submission's data-plane settings. A landing that gives up does
so after 30\,s, the submission's setting, and \tabref{tab:ctl-arms} gives each arm's choice.

\paragraph{Arms.} The host tier of the engine's own cache on each prefill server is the size of the arena \sys gives
that server (\natHost, \natHostTotal in all). With load balancing over sixteen servers instead of session affinity, a
turn seldom reaches the server that holds its session. The shared store demotes the prefill copy over the link with the lowest path cost that has free space. This
placement favors the shared store over placing blocks by free space or at random. With session affinity instead of
load balancing, the shared store served \shmAffSix against \shmLbSix tokens/s per GPU at 525 sessions and 600\,GiB per
node, so we report it with load balancing. Seeds 42, 43 and 44 start each session at a different point of its trace.

\begin{table}[htp]
\centering
\small
\caption{The arms of the controlled experiments. \emph{Main copy} is where a stored prefix's one main copy resides
right after the request that computed the prefix, \emph{decode copy} what happens to decode's KV when the request
ends, and \emph{at rest} the memories that hold KV no running request uses. Every arm except the engine's own cache
uses \sys's data plane and directory, so only the named choices differ.}
\label{tab:ctl-arms}
\setlength{\tabcolsep}{4pt}
\begin{tabular}{@{}>{\raggedright\arraybackslash}p{3.0cm}>{\raggedright\arraybackslash}p{2.5cm}>{\raggedright\arraybackslash}p{1.5cm}>{\raggedright\arraybackslash}p{2.8cm}>{\raggedright\arraybackslash}p{3.7cm}@{}}
\toprule
Arm & Main copy & Decode copy & At rest & Eviction; landings \\
\midrule
engine's own cache & each prefill server's own & freed & that server's HBM and a \natHost host tier & the engine's; turns routed to the server that holds the session; no landings \\
shared store & the prefill copy, demoted to a host pool over all eight nodes & freed & host memory of all nodes & by recency; landings wait \\
shared store, benchmark-tuned eviction & as the shared store & freed & as the shared store & the benchmark-tuned value order; wait \\
\midrule
hand-off copy as the main copy, recency eviction & decode's copy & stays as the main copy & decode HBM, host memory of all nodes & by recency; give up (wait: \figref{fig:ablation}) \\
\sys's structure, recency eviction & decode's copy & stays & + prefill HBM (host overflow parked there) & by recency; as above \\
\sys's structure, eviction by value without idle ages & decode's copy & stays & as above & value per byte with the measured reuse statistic, no idle ages; as above \\
\sys & decode's copy & stays & as above & value per byte with the dead age estimated at run time~(\secref{sec:design-evict}); wait \\
\sys, benchmark-tuned & decode's copy & stays & as above & value per byte with age classes and return chances fitted to this client (its 300\,s idle cap); give up (wait: 600\,GiB rows of \tabref{tab:ctl-goodput}, \figref{fig:ablation}) \\
\bottomrule
\end{tabular}
\end{table}

\begin{table}[htp]
\centering
\small
\caption{Goodput on TensorRT-LLM for Muse Spark on 32 GB300 GPUs. A system with \sys keeps more sessions within the
latency target. Columns give the highest measured throughput with a P90 TTFT of at most 10\,s, the sessions at which
it was reached, and the P90 TTFT and P90 per-user speed at that point. Each seed has its own goodput point, and a row
gives the mean over the n seeds with a point within the target and the range of their P90 TTFT.}
\label{tab:ctl-goodput}
\setlength{\tabcolsep}{4pt}
\begin{tabular}{@{}lrrrrr@{}}
\toprule
Arm & Sessions & Goodput & P90 time to & P90 per-user & n \\
 & & (tokens/s per GPU) & first token & speed (tokens/s) & \\
\midrule
\multicolumn{6}{@{}l}{\emph{Full host memory}} \\
engine's own cache & 450 & 64.5k & 6.4--6.6\,s & 132 & 3 \\
shared store & 525--600 & 87.5k & 3.9--6.8\,s & 112 & 3 \\
shared store, benchmark-tuned eviction & 600 & 97.7k & 4.9\,s & 107 & 1 \\
\sys & 756 & 113.3k & 5.4--6.6\,s & 90 & 3 \\
\sys, benchmark-tuned & 756 & 113.9k & 5.0--6.6\,s & 90 & 3 \\
\midrule
\multicolumn{6}{@{}l}{\emph{600\,GiB of host memory per node}} \\
shared store & 525 & 81.2k & 5.9--6.5\,s & 117 & 3 \\
shared store, benchmark-tuned eviction & 600 & 90.7k & 8.3\,s & 112 & 1 \\
\sys & 756 & 108.9k & 6.6--9.6\,s & 94 & 3 \\
\sys, benchmark-tuned; landings wait & 756 & 109.6k & 7.5--7.9\,s & 93 & 3 \\
\bottomrule
\end{tabular}

\end{table}

\paragraph{Goodput across seeds and targets.} With full host memory and runs paired by seed, \sys's goodput was \ctlOverNat that of the
engine's own cache, with a 95\,\% interval of \ctlOverNatCI, and \ctlOverShm that of the shared store, with an
interval of \ctlOverShmCI (Student's $t$, two degrees of freedom). With 600\,GiB per node, \sys's goodput was \ctlOverShmSix that of the shared
store (\ctlOverShmSixCI). The order of the arms does not depend on the 10\,s target.
With full host memory, the goodput points were the same at 8 and 20\,s, and at 5\,s \sys reached
\ilThreeSixSevenFive, the benchmark-tuned \sys \gpAtrFive and the engine's own cache \gpNatFive. Scored on the requests that ended in minutes 30 to 60, the
arms kept their order in every seed, and \sys's goodput was on average \shOverNat that of the engine's own cache and
\shOverShm that of the shared store. The arms reach their goodput at different per-user speeds, because a deployment
trades throughput for per-user speed along one line traced by the decode batch size. All but one of the
\ctlLineRuns runs that met the target lay within \ctlLineDev of one line ($R^2=\ctlLineRtwo$).

\paragraph{Structure and eviction.} We crossed the structure (the hand-off as the store, KV at rest in decode and
prefill HBM, one main copy) with the eviction policy (recency against the benchmark-tuned value order) and measured
goodput with full host memory. The shared store served \gpShmAuto with recency and \gpShmVAuto with the
value order, and \sys's structure \gpLFourAuto and \gpAtrFortyTwo. Each factor raised goodput at either setting
of the other, and the structure accounted for the larger difference, a factor of \fctStructAuto against \fctEvictAuto
for the eviction policy (\fctStructSix and \fctEvictSix with 600\,GiB per node). With full host memory, \sys's
structure with recency eviction ran only at 756 sessions, where this arm met the target. Its cell is therefore a lower
bound, and so is the structure's factor with recency eviction. The factorial uses one seed. At the overloaded point,
both factors raised throughput in every seed~(\tabref{tab:ctl-ladder}).

\paragraph{The ladder, per seed.} \tabref{tab:ctl-ladder} adds \sys's mechanisms one at a time at 756 sessions with
600\,GiB per node and repeats the ladder at 600 sessions, where memory is not the bottleneck. At 756 sessions, each step
raised throughput in every seed. With every landing waiting, as in \figref{fig:ablation}, the benchmark-tuned \sys
served \ldwLFiveRange and \sys \ldwIlThreeRange tokens/s per GPU, every run within the target. Without the prefill-HBM
tier, the benchmark-tuned arm served \abNoP less and missed the target in every seed, holding \etNoPAtRest of KV at
rest against \etWithPAtRest with the tier.

\begin{table}[htp]
\centering
\footnotesize
\caption{The mechanisms one at a time: tokens/s per GPU over the scored hour and, in parentheses, the P90 TTFT in
seconds, with 600\,GiB of host memory per node and a client idle cap of 300\,s. A dagger marks a miss of the 10\,s
target. Every arm but the two shared stores gives up landings after 30\,s, and \figref{fig:ablation} shows the arms at 756
sessions with every landing waiting.}
\label{tab:ctl-ladder}
\setlength{\tabcolsep}{3.5pt}
\begin{tabular}{@{}>{\raggedright\arraybackslash}p{4.3cm}rrrr@{}}
\toprule
 & \multicolumn{3}{c}{756 sessions, by seed} & 600 sessions \\
\cmidrule(lr){2-4}
Arm & 42 & 43 & 44 & seed 42 \\
\midrule
shared store & 54.5k (61.7)$^\dagger$ & 50.2k (71.9)$^\dagger$ & 51.6k (65.3)$^\dagger$ & 82.2k (12.5)$^\dagger$ \\
shared store, benchmark-tuned eviction & 67.2k (45.1)$^\dagger$ & 60.5k (52.2)$^\dagger$ & 59.8k (51.0)$^\dagger$ & 90.7k (8.3) \\
\midrule
hand-off copy as the main copy, recency eviction & 79.4k (37.8)$^\dagger$ & 58.0k (67.0)$^\dagger$ & 54.1k (80.9)$^\dagger$ & 98.5k (3.9) \\
\sys's structure, recency eviction & 84.9k (34.8)$^\dagger$ & 62.3k (81.1)$^\dagger$ & 71.6k (43.9)$^\dagger$ & 100.5k (3.0) \\
\sys's structure, eviction by value without idle ages & 94.9k (25.8)$^\dagger$ & 64.8k (70.5)$^\dagger$ & 77.5k (42.1)$^\dagger$ & 100.2k (3.1) \\
\sys, benchmark-tuned & 112.6k (6.9) & 105.5k (10.7)$^\dagger$ & 107.2k (8.3) & 100.1k (3.0) \\
\sys & 109.9k (7.1) & 94.5k (17.4)$^\dagger$ & 86.3k (37.5)$^\dagger$ & -- \\
\midrule
\sys, benchmark-tuned, without the prefill-HBM tier & 103.0k (13.8)$^\dagger$ & 83.7k (30.0)$^\dagger$ & 95.3k (20.6)$^\dagger$ & 100.1k (3.0) \\
\bottomrule
\end{tabular}

\end{table}

\begin{figure}[t]
\centering
\includegraphics[width=\linewidth]{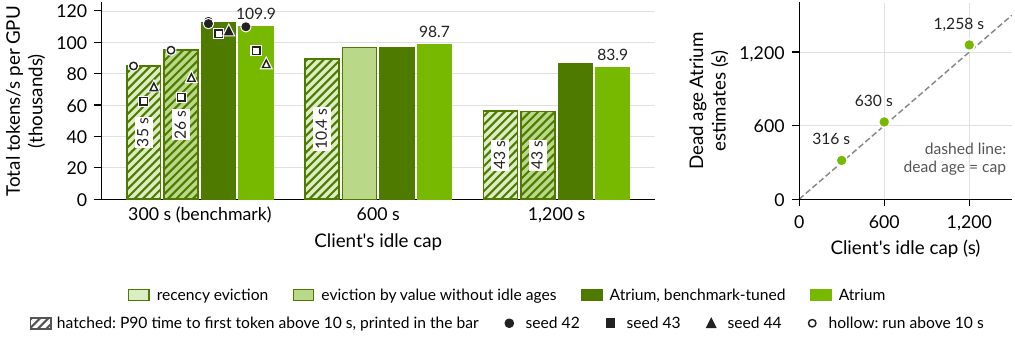}
\caption{Eviction policies as the client's idle cap moves from the benchmark's 300\,s. Left: throughput at 756
sessions with 600\,GiB of host memory per node. Every arm runs \sys's structure with landings that give
up after 30\,s. A hatched bar misses the target and
shows its P90 time to first token. At 300\,s, where every arm ran three seeds, markers show each run
(filled: within the target). Right: the final dead age~(\secref{sec:design-evict}) that \sys estimated in each of
its three runs, reached \deadAgeDoneThree, \deadAgeDoneSix and \deadAgeDoneTwelve minutes into
the scored hour. No dead age was in force during the first \deadAgeFromThree, \deadAgeFromSix and \deadAgeFromTwelve minutes.}
\label{fig:ctl-evict}
\end{figure}

\paragraph{Eviction before and after the dead age.} Until its estimate of the dead age is trusted, \sys makes the decisions of
the value order without idle ages~(\figref{fig:ctl-evict}). At 756 sessions with 600\,GiB per node and waiting
landings, \sys and the value order without idle ages had the same hit rate, \dwBeforeHit, over the requests that ended
in minutes 10 to 20. Over minutes 30 to 60, with a dead age in force, \sys served \dwAfterAtr tokens/s per GPU and the
value order \dwAfterVZero.

\paragraph{Directory cost and scaling.} We replayed the request stream of the benchmark-tuned one-hour run at 756 sessions through the single-threaded service
for one, two, four and eight systems at once, each system with its own GPUs, host memory and sessions. With one system the
replay needed \dirCpuReplayOne per request; with eight it needed \dirCpuReplayEight, because the periodic tick scans
candidates over the whole pool. One core saturates at about \dirSatReq requests per second, \dirSatSys systems of this
workload, while lookup, acquire and finish stay at or below \dirCoreCallMax at P99.

\ifcsname proposition\endcsname\else\newtheorem{proposition}{Proposition}\fi
\ifcsname corollary\endcsname\else\newtheorem{corollary}{Corollary}\fi

\section{Capacity model}
\label{app:model}

The model of \secref{sec:bound} has three steps. Under an eviction policy, the hit rate depends on the distinct
KV held per session, the hit rate determines the prompt tokens prefill computes, and these tokens bound the
throughput at which the time to first token (TTFT) reaches its target.

\subsection{Setting and propositions}
\label{app:model-props}

\paragraph{Setting.} We model $S$ sessions in a closed loop. A turn sends a prompt of $L$ tokens, of which prefill
computes $U$ and the cache supplies the rest, so the token hit rate is $h = 1-\mathbb E U/\mathbb E L$. The turn is
in service for $t_{\mathrm{TTFT}}+t_{\mathrm{dec}}$ (queueing, prefill, and decode for $t_{\mathrm{dec}}$). The session
then idles for $t_{\mathrm{think}}$ before its next turn; $\lambda$ turns end per second. With
$L+L_{\mathrm{out}}$ tokens of prompt and output per turn, the throughput per GPU on $G$ GPUs is
$X=\lambda\,\mathbb E[L+L_{\mathrm{out}}]/G$. KV memory is $M_{\mathrm P}$, $M_{\mathrm D}$ and $M_{\mathrm H}$ bytes in
prefill HBM, decode HBM and host arenas, excluding engine working space. The decoding requests' KV is
$M_{\mathrm{run}}$. The context \emph{at rest} of a non-decoding session is the KV of all its live chains,
$\kappa$ bytes.

\begin{proposition}[Distinct capacity]\label{prop:capacity}
Assumptions. (A1) A decoding request's KV is in decode HBM. (A2) A design keeps KV at rest only in tiers it
manages. (A3) A byte held twice counts once. Let $D$ be the distinct KV a design can keep at rest. Then
\begin{align*}
D_{\text{per server}} &\le \textstyle\sum_s \min\!\bigl(\kappa_s,\ M_s - M_{\mathrm{run},s}\bigr),\quad
M_s=M_{\mathrm P,s}+M_{\mathrm H,s}, \\
D_{\text{store}} &\le M_{\mathrm H} - M_{\mathrm{run}} + M_{\mathrm{transit}}, \qquad
D_{\text{\sys}} \le M_{\mathrm H} + (M_{\mathrm D}-M_{\mathrm{run}}) + M_{\mathrm P},
\end{align*}
where $\kappa_s$ is the KV at rest of the sessions routed to server $s$ and $M_{\mathrm{run},s}$ the prefixes that
server $s$ keeps for its running requests while decode holds the working copy
($\sum_s M_{\mathrm{run},s}\le M_{\mathrm{run}}$). A store that holds the main copy also holds it for running
requests, so their decode copies are second copies. $M_{\mathrm{transit}}\le M_{\mathrm P}$ is the KV
whose main copy is still in prefill HBM before it moves to the store. $M_{\mathrm{run}}$ is each design's own and
grows with the turns the design serves.  Partitioning never
reduces the bytes that overflow,
$\sum_s (\kappa_s-M_s)^+ \ge (\sum_s \kappa_s-\sum_s M_s)^+$, so it never increases $D$, although it can raise the hit
rate of a policy that is not optimal~\cite{talus}.
\end{proposition}

\begin{proposition}[Working set]\label{prop:little}
Assumptions. (B1) The window is stationary. (B2) A returning turn reads its session's whole context.
(B3) Multiplying $S$ and $D$ by the same factor leaves each session's process of turns, with their $L$ and $U$, and
idle times unchanged in distribution. (i) By Little's law, $\lambda t_{\mathrm{dec}}$ sessions decode on average, and
the hit rate without eviction, $h_\infty$, requires every other context at rest, a mean of
$(S-\lambda t_{\mathrm{dec}})\,\bar\kappa$ bytes. (ii) A policy $\pi$'s hit rate is a function $h_\pi(D/S)$ of the
capacity per session alone. If it is non-decreasing, it reaches $h_\infty$ at $D/S=w_\pi$, its working set per
session.
\end{proposition}

\begin{corollary}[Capacity cliff]\label{cor:cliff}
With the same policy, the hit rate starts to fall at $S_c=D/w_\pi$ sessions, proportional to the distinct capacity,
unless prefill saturates at fewer sessions~(\secref{app:model-predicts}).
\end{corollary}

\begin{proposition}[Prefill bound]\label{prop:prefill}
Assumptions. (C1) Prefill computes exactly $U$ tokens per turn, including recomputation after a failed read.
(C2) Computing $m$ tokens after $q$ cached ones costs $m\,(\alpha+\beta(q+m/2))$ GPU-seconds. (C3) The
$G_{\mathrm P}$ prefill GPUs meet the TTFT target only while busy at most a fraction $\rho^\ast$ of the time. Then
$\lambda\,\mathbb E[U(\alpha+\beta(L-U/2))]\le\rho^\ast G_{\mathrm P}$. With
$\tilde L=\mathbb E[U(L-U/2)]/\mathbb E U$, the mean context position of a computed token,
\[
\lambda\,\mathbb E U \;\le\; C_P=\frac{\rho^\ast G_{\mathrm P}}{\alpha+\beta\tilde L},\qquad
X \;\le\; \frac{C_P\,\mathbb E[L+L_{\mathrm{out}}]}{G\,\mathbb E U}\;=\;\frac{\Theta}{\mathbb E U},
\]
where $C_P$ is the computed-token rate at the context position $\tilde L$. Equality holds when prefill is saturated,
busy a fraction $\rho^\ast$ of the time. The form we fit, $X\approx\Theta/U$ with $U$ a run's mean and one $\Theta$
for the designs, replaces $\tilde L$ by the operating context $L$, because a turn near $h\to1$ computes its $U$ tokens
at the end of its context. This approximation overstates the attention term by a factor of about $1+U/(2L)$
(\mcSecondOrder at $U/L\approx\mcUoverL$), which the fitted $\Theta$ absorbs.
This bound is the prefill bound of \secref{sec:bound}, $X\le C_P/((1-h)\,G)$, up to
$\mathbb E[L+L_{\mathrm{out}}]/\mathbb E L$ and with the attention term of (C2).
\end{proposition}

\subsection{What the model predicts}
\label{app:model-predicts}

(a) \emph{Hit rate as capacity per session falls.} With $D$ from Proposition~\ref{prop:capacity}, $h=h_\pi(D/S)$ is
flat until $D/S=w_\pi$ and then falls. (b) \emph{The knee.} The target holds while $\lambda(S)\,U(S)\le C_P$, with
$\lambda(S)=S/(t_{\mathrm{think}}+t_{\mathrm{TTFT}}+t_{\mathrm{dec}})$ and $U(S)=L\,(1-h_\pi(D/S))$. The knee $S^\ast$
is the fixed point $\lambda(S^\ast)U(S^\ast)=C_P$. Where $U$ rises steeply at the cliff,
$S^\ast\approx D/w_\pi\propto D$. Otherwise prefill places the knee at $U\approx L(1-h_\infty)$, and more capacity moves it
little. (c) \emph{Throughput at the knee.} With one constant $\Theta$ fitted for the designs on the same hardware and
workload, $X^\ast\approx\Theta/U(S^\ast)$, so the goodput ratio of two designs is about the inverse ratio of their
computed tokens per turn at their knees.

\subsection{Closure on measured data}
\label{app:model-closure}

\begin{figure}[t]
\centering
\includegraphics[width=\linewidth]{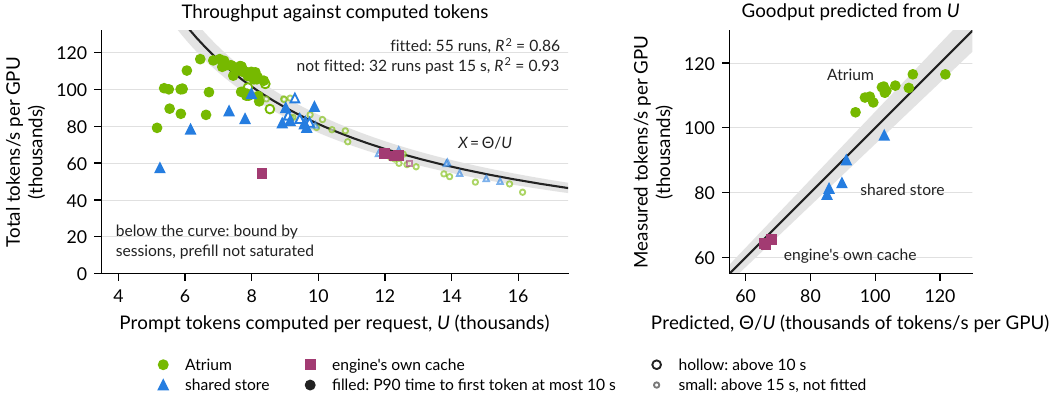}
\caption{One fitted constant relates throughput to computed tokens. Left: throughput against prompt tokens computed
per request for the \mcRunsN completed runs of the controlled experiments on TensorRT-LLM with that count recorded
over one-hour windows at every host-memory size, seeds 42 to 44 and idle caps of \idleCap and \mcCapLong. The curve is
$X=\Theta/U$ fitted once on the \mcFitN runs with a P90 TTFT between \mcSatP and \mcNearP; the band is $\pm1$
residual standard deviation. Small hollow markers are the unfitted runs above \mcNearP. Right: each design's goodput
predicted by $\Theta/U$, with $\Theta$ fitted on the other designs' runs only, against the measured goodput. The
diagonal marks equality and the band $\pm$\mcBand. The axes do not start at zero. The panel draws \mcGoodN of the
\mcGoodAllN goodput points. For the shared store with full host memory, the panel draws the run that met the target at 600 sessions. The panel omits the SGLang one-hour run, \yBest against a bound of \mcSGLbound.}
\label{fig:model-closure}
\end{figure}

\paragraph{The prefill bound.} \figref{fig:model-closure} tests Proposition~\ref{prop:prefill} on the \mcRunsN completed
runs of the controlled experiments on TensorRT-LLM~(\secref{sec:eval-setup}) whose computed tokens are recorded, at
idle caps of \idleCap and \mcCapLong. We fit one constant on the \mcFitN runs whose prefill queue had formed (P90
TTFT of at least \mcSatP) and that met or nearly met the target (at most \mcNearP). The fit gives
$\Theta=\mcTheta$ tokens/s per GPU times tokens per turn ($\pm$\mcThetaSe), with residual \mcResid and
$R^2=\mcRtwo$. At \mcGoodInN of the designs' \mcGoodAllN goodput
points~(\tabref{tab:ctl-goodput}) the prefill tier computed \mcCPGoodIn, and the other designs' $\Theta$ with each design's
own measured $U$ predicted its goodput within \mcPred. The other two points are the shared store's with full host
memory in seeds 43 and 44, at 525 sessions, where the prefill tier computed \mcCPGoodLow and the goodput lay
\mcGoodLowUnder below the prediction. \sys's goodput
points lay \mcAtrAbove above their prediction.
On SGLang, the \sessBest-session one-hour run of \secref{sec:eval-bound} served \yBest tokens/s per GPU,
\mcSGLratio of a bound of \mcSGLbound. This bound combines five prefill instances at \pNewRate new tokens
per second each, the rate they computed in full batches, the run's hit rate of \hitBest and its 36 GPUs, with one prefill rate at every
context length.

\paragraph{Distinct capacity.} \figref{fig:capacity-loss} applies Proposition~\ref{prop:capacity} to the TensorRT-LLM
testbed at 600\,GiB per node and 756 sessions. \sys held \mcAtRest at rest and \mcRunning of running KV as main
copies, \mcDatr in all. With $M_{\mathrm H}={}$\mcMhostAtr, $M_{\mathrm D}={}$\mcMdecAtr and
$M_{\mathrm P}={}$\mcMpreAtr, the bound on \sys's KV at rest is \mcBoundAtr, against \mcStoreBound for the shared store.
In its own run at this load, which missed the target, the shared store held \mcDshm of main copies. Its running
requests occupied \mcShmRunning of decode HBM, and the store held this KV a second time, leaving \mcDshmWait for
sessions between turns. The engine's own cache did not run at this memory size. Its per-server bound, with running
KV estimated from \sys's by Little's law, leaves \mcDnatWait in \mcPools private pools. This scaling reproduces the shared store's measured running KV at \mcLittleN load points within \mcLittleFit.
To reach the infinite-cache hit rate, the returning sessions need \mcWorkingSet of full-attention KV, \mcWperSess per
session. At their goodput points with
600\,GiB per node, the shared store (525 sessions) and \sys (756) held about the same full-attention KV per session
between turns, \mcShmGoodPer and \mcAtrGoodPer. The ratio of sessions, \mcGoodSessRatio, matches the
ratio of KV held, \mcGoodFaRatio, as Corollary~\ref{cor:cliff} predicts.

\subsection{Proofs and derivations}
\label{app:model-proofs}

\paragraph{Proposition~\ref{prop:capacity}.} Copies not yet moved to the store are main copies too and form $M_{\mathrm{transit}}$,
measured at \mcStoreSide on the prefill side.
We neglect the KV a running request has generated so far, which is not yet in the store and is under \mcGenUnder of
a context in the measured runs. In \sys, a secondary copy occupies only free space, is uncounted and is dropped once
the space is needed~(\secref{sec:design-copy}), so it never lowers $D$. The positive part is subadditive,
$(x+y)^+\le x^++y^+$, which gives the partitioning inequality. $\square$

\paragraph{Proposition~\ref{prop:little}.} Queued and idle sessions both count: their KV is at rest.
By (B3), scaling $S$ and $D$ together leaves each session's turns and their $U$ unchanged in distribution,
so $h=1-\mathbb E U/\mathbb E L$ depends on $D/S$ alone. (B3) holds when the GPUs scale with $S$. With a fixed
number of GPUs, (B3) holds approximately and only below the knee at which prefill saturates, because past the knee
the queue lengthens the time a context waits at rest. Monotonicity in $D/S$ holds for stack policies such as recency eviction
and is an assumption for others. The corollary follows because $h_\pi(D/S)=h_\infty$ iff $S\le D/w_\pi$. $\square$

\paragraph{Proposition~\ref{prop:prefill}.} By (C3) the prefill GPUs supply at most $\rho^\ast G_{\mathrm P}$
GPU-seconds per second, so $\lambda\,\mathbb E[U(\alpha+\beta(L-U/2))]\le\rho^\ast G_{\mathrm P}$,
which is $\lambda\,\mathbb E U\,(\alpha+\beta\tilde L)\le\rho^\ast G_{\mathrm P}$ by the definition of $\tilde L$.
This inequality is $\lambda\,\mathbb E U\le C_P$, and $X=\lambda\,\mathbb E[L+L_{\mathrm{out}}]/G$ gives the bound.
With heavy-tailed $L$ the per-turn form is exact because aggregate work is not a function of the aggregate hit
rate. $\square$

\paragraph{Fitting $\Theta$.} $\Theta=\exp(\overline{\log(XU)})$ minimizes $\sum(\log X-\log \Theta+\log U)^2$. Its
relative standard error is the standard deviation of $\log(XU)$ over the square root of the number of runs.

\paragraph{Landings that give up.} Past the knee, the queue lengthens $t_{\mathrm{TTFT}}$ and the time a
context waits at rest, lowering $h$ and raising $U$. A landing that waits longer than \mcGiveUp gives up, and its
turn computes its whole prompt, about $L/U\approx\mcWholeTurns$ turns of prefill work at $U\approx{}$\mcUKnee.

\section{Background details}
\label{app:background}

\paragraph{Cache tiers and idle prefill HBM~(\secref{sec:bg-loss}).} A per-server cache has GPU pages~\cite{sglang}, a
host tier~\cite{hicache}, and optionally a pooled storage tier~\cite{mooncake}. Even at the heaviest prefill load of a
measured run, \pFreeGiB per prefill GPU remained free, and the prefill KV pool was \pPoolFree free on average.

\paragraph{Throughput bounds~(\secref{sec:bound}).} Output tokens are under one percent of all tokens in the evaluated
workload, so the input-token bound $C_P/(1-h)$, divided by the GPU count, bounds throughput per GPU. Decode produces at
most $R\,B\,k/t_{\mathrm{step}}$ tokens per second, for $R$ ranks with $B$ running requests each, $k$ tokens per
request per step and step time $t_{\mathrm{step}}$.

\end{document}